\documentclass[journal]{IEEEtran}
\usepackage{graphicx}
\usepackage{amsmath}
\usepackage[noend]{algpseudocode}
\usepackage{algorithmicx,algorithm}
\usepackage{amsthm}
\usepackage{amsfonts}
\usepackage {subfigure}

\usepackage{color}
 
\usepackage{setspace}
\newtheorem{Lemma}{Lemma}
\newtheorem{Theorem}{Theorem}

\newtheorem{Proposition}{Proposition}
\newtheorem{Definition}{Definition}
\newtheorem{Assumption}{Assumption}
\usepackage{amssymb}
\usepackage{color}
\graphicspath{{images/}}
\usepackage{booktabs}
\usepackage{multirow} 
\usepackage{makecell}
 \usepackage[numbers,sort&compress]{natbib}
 \newtheorem{remark}{Remark}
\usepackage{stfloats}
\usepackage{amsmath}
\usepackage{amssymb}
\usepackage{enumitem}
\usepackage{threeparttable}
\usepackage{comment}
\usepackage{bm}
\usepackage{colortbl}
\usepackage{tabularx}
\usepackage[table]{xcolor}
\newcommand{\rev}[1]{{\color{black}#1}}
\begin{document}	
\title{Thermodynamics of Computing Power Networks: A Reaction-Advection-Diffusion Framework}
	
\author{Wen-Yu Dong, Shaoshi Yang,~\IEEEmembership{Senior Member,~IEEE}, Chingfei Amber Wu, Song Zhao,  Rui-Si Han, Xinying Guo,\\ Qi Bi,~\IEEEmembership{Fellow,~IEEE}, Sheng Chen,~\IEEEmembership{Life Fellow,~IEEE}	%
	
	\thanks{W.-Y. Dong, S. Zhao and Q. Bi are with Future Technology Research Center, China Telecom Research Institute, Beijing 102209, China (E-mails: dongwy@chinatelecom.cn; zhaosong1@chinatelecom.cn; qibi@chinatelecom.cn).} %
		\thanks{S. Yang is with the School of Information and Communication Engineering, Beijing University of Posts and Telecommunications, and also with the Key Laboratory of Mathematics and Information Networks, Ministry of Education, Beijing 100876, China (E-mail:  shaoshi.yang@bupt.edu.cn).} %
		\thanks{C. A. Wu is independent researcher, Torrance, California, USA (E-mail: 1090962@etusd.org).}  
	\thanks{R.-S. Han is with Cloud Network Operating System R\&D Center, China Telecom, Beijing 102209, China (E-mail: hanruisi@chinatelecom.cn).} %
	\thanks{X. Guo is with Key Laboratory of Grain Information Processing and Control (Henan University of Technology), Ministry of Education; and also with College of Information Science and Engineering, Henan University of Technology, Zhengzhou 450001, China (email: guoxinying@haut.edu.cn).} %
	\thanks{S. Chen is with the School of Electronics and Computer Science, University of Southampton, Southampton SO17 1BJ, U.K. (E-mail: sqc@ecs.soton.ac.uk).} %
	\vspace*{-3mm}
}

	
	
\maketitle 
\vspace{-0.5cm}

\begin{abstract}
	\rev{The integration of communication and computation in computing power networks (CPNs) calls for a spatial model of workload generation, transport, redistribution, and processing. This paper develops a thermodynamics-inspired continuum framework governed by a reaction-advection-diffusion (RAD) equation. Advection represents directed workload transport, diffusion abstracts load balancing, and source and sink terms account for task generation and computation service. Because the RAD balance constrains only the weighted divergence of transport velocity, we reconstruct a representative field by minimizing a density-weighted quadratic transport action under this balance. The resulting weighted Poisson equation characterizes a potential whose negative gradient defines the reconstructed macroscopic velocity field. We further derive the task-compute flux and a source-aware material-growth identity that distinguishes transport compression from instantaneous workload accumulation. Separately, under explicit throughput and coordination-power assumptions, we derive an infrastructure-density scaling relation in which the energy-efficiency-maximizing node density exhibits inverse-square-root dependence on the coordination-cost coefficient when coordination power scales quadratically with node density. Controlled simulations examine transport-field reconstruction, while observed Milan Internet activity drives synthetic task arrivals for comparisons of five routing and execution schemes and continuous finite-buffer simulations. The latter exhibit different completion and buffer-loss outcomes across activity patterns, with reconstruction based on a loss-aware workload balance.}
\end{abstract}

 
\section{Introduction}\label{S1}  

\IEEEPARstart{T}{he} integration of communication and computing infrastructures represents an architectural shift in next-generation wireless systems. Emerging applications, such as cooperative sensing in low-altitude wireless networks \cite{Ding2026CooperativeISAC}, require information processing across distributed network nodes. To satisfy the latency and processing demands of such applications, networks are evolving into computing power networks (CPNs), where edge servers and cloud centers provide distributed computing capabilities \cite{tang2024survey,Letaief2022,kianpisheh2023survey}. \rev{In a practical CPN, a mobile user generates a computational task, which is transmitted through the access and transport network to an edge server or cloud center. The task may wait in a queue before its workload is processed. Network operation therefore involves coordinating task forwarding and offloading with the spatial distribution of outstanding workload and the computing resources available at candidate servers, rather than optimizing data delivery alone.}

In operational environments, computational task generation is rarely static or uniformly distributed. \rev{For example, a moving crowd or a temporary event can shift task arrivals from one region to another while edge servers remain geographically fixed. A region that was lightly loaded may become a hotspot, while a previously busy region may still contain unfinished work. The network may respond by forwarding or offloading tasks to other servers, while local execution removes workload from the outstanding backlog. Such non-stationary spatial demand, often described as the digital tide \cite{Abkenar2022, Wang2024}, creates a dynamic imbalance between the locations where computational work is generated and the locations where computing resources are available.}

Classical analyses of computation offloading and edge computing predominantly rely on static network graph models and queueing theory. \rev{These approaches remain useful for characterizing per-server queues, delay, and resource allocation, but do not directly describe how workload evolves and redistributes over a continuous spatial domain. Conversely, a spatial transport model that conserves workload cannot by itself represent both the arrival of new computational work and the removal of completed work. A macroscopic model must therefore account for workload generation, spatial transport, load redistribution, and local computation.}

\rev{We represent outstanding computational work by a continuous spatial density coupled to a discrete set of geographically fixed computing nodes. In the proposed reaction-advection-diffusion (RAD) framework, new arrivals enter through a source term, directed transport of outstanding workload induced by user mobility and network forwarding is represented by advection, local redistribution due to load balancing is represented by diffusion, and computation removes workload through a reaction sink. Here, diffusion is a continuum-level abstraction of load-balancing operations, not a claim that individual tasks physically diffuse. Because arrivals add workload and computation removes it, the resulting workload field is non-conservative. }

 \vspace*{1mm}

\subsection{Related Works}\label{sec:related_works}

\subsubsection{Non-Stationary Queueing and Fluid Approximations}
\rev{Non-stationary queueing models characterize queue evolution under time-varying arrivals and service conditions. Pointwise stationary approximations apply stationary queueing formulas using instantaneous system parameters \cite{GreenKolesar1991PSA,Whitt1991PSA}, while fluid-flow and backlog-carryover approximations account for transient queue dynamics and unfinished work \cite{WangTipperBanerjee1996PSFFA,Stolletz2008SBC}. Learning-based surrogates have also been developed for transient analysis of non-Markovian queues \cite{Garyfallos2025NeuraliNQ}. These approaches primarily characterize queue-level workload dynamics, whereas spatially distributed computing systems also require a description of how unfinished work is transported between locations.}

\subsubsection{Mean-Field Models and Dimension Reduction}
\rev{Mean-field models describe large populations of interacting agents through aggregate state distributions, reducing the need to track individual agents. In mean-field game formulations, population dynamics and individual control decisions are commonly characterized by coupled Hamilton--Jacobi--Bellman and Fokker--Planck equations \cite{LasryLions2007MFG,HuangMalhameCaines2006NCE,BensoussanFrehseYam2013MFG,Wang2024}. Applications to edge computing include decentralized control, scheduling, and dynamic service pricing \cite{MFGEdge2024TMC,WangYeLui2023MFGPricingToN}. These studies primarily address population-level dynamics and control policies, while the present modeling problem concerns reconstructing a workload-transport field consistent with task arrivals, spatial redistribution, and local processing.}

\subsubsection{\rev{Continuum-Field Models for Non-Stationary Networks}}
\rev{Continuum-field models provide a spatial description of aggregate network dynamics. The fluid-spatiotemporal stochastic geometry (F-STSG) framework relates evolving spatial densities to macroscopic information-flow fields and their reconstruction \cite{Dong2026FSTSG,Dong2026FSTSGIoTJ}. Continuum-field methods have also been applied to flux-aware infrastructure provisioning in UAV logistics networks \cite{Dong2026TMC}, time-varying interference analysis in satellite networks \cite{Dong2026FSAT}, and digital twin synchronization in mobile swarms \cite{Dong2026TDT}. These studies illustrate how spatial density and transport fields can support network modeling and resource planning.  Unlike conservative information-flow models, a CPN workload field is inherently non-conservative because arrivals add work and localized computation removes it. Consequently, transport-field reconstruction is coupled to a global generation--service compatibility condition, and local workload evolution requires separating advective compression from diffusive redistribution and source--sink imbalances.}

\subsubsection{Data-Driven Control and Mobility-Aware Migration}

 \rev{Recent studies have investigated task scheduling and offloading through graph-guided resource allocation, priority-aware decisions, and dynamic vehicular computing \cite{Li2025Spatiotemporal,Zhang2024BOMT,Cao2026DRIVE}, as well as AI-based cloud scheduling and adaptive multi-cloud routing \cite{SahuVerma2026EnergyScheduling,RanjithChandrasekar2025MultiCloud}. Related approaches address mobility-aware service placement, model predictive control, wireless transmission optimization, and asynchronous distributed coordination \cite{Ouyang2018FollowMe,Wang2022EdgeIntelligenceMPC,Luo2021RIS,RN948,RN1277,hou2026asyncfedsar}. These studies primarily focus on scheduling, routing, transmission, or coordination decisions in their respective settings, rather than a continuum description of unfinished computational workloads undergoing transport, diffusion, and localized processing.}

\subsubsection{Spatial Routing and Flow Control Paradigms}
\rev{Spatial routing methods include geographic and gradient-based forwarding \cite{KarpKung2000GPSR,Intanagonwiwat2000DirectedDiffusion}, queue-aware approaches such as join-the-shortest-queue and back-pressure routing \cite{Winston1977JSQ,Weber1978JSQ,TassiulasEphremides1992Backpressure}, and extensions to wireless computing networks \cite{Mahfujul2024AugmentedBP}. Recent CPN studies investigate computing-aware routing and scheduling \cite{Feng2025CaRCS,Xie2025Priority,Nie2025TSNCPN}, while potential-based routing and vorticity-aware forwarding provide alternative descriptions of network transport \cite{Luo2024PMPF,Dong2026VDR}. Related research also addresses network topology optimization, connectivity, and robust localization \cite{zhang2026multiobjective,chen2026cuiot,Fan2026SecureLocalization}, as well as optical-network automation and hierarchical path computation \cite{Xiao2025ONRAP,Xiao2026HierarchicalPCE}. These studies primarily concern routing, resource allocation, and network operation, while a complementary modeling question is how unfinished computational work evolves under task arrivals, spatial redistribution, and localized processing.}

\rev{These studies provide established approaches to temporal workload dynamics, population-level control, spatial transport, and discrete routing and resource allocation. In CPNs, outstanding computational workload is generated by new requests, redistributed through forwarding and load balancing, and removed through computation service. Although existing studies address different aspects of these processes, a unified spatial description of how workload generation, transport, and computation jointly govern workload evolution remains insufficiently explored. Moreover, workload balance alone does not uniquely determine the underlying transport field, leaving the spatial direction and distribution of workload transfers unresolved. Table~\ref{tab:qualitative_comparison} summarizes the modeling scopes and theoretical characteristics of representative approaches.}
 
\begin{table*}[t]
	\centering
	\footnotesize
	\caption{Comparison of Representative Queueing, Continuum-Field, and CPN Control Formulations}
	\label{tab:qualitative_comparison}
	\vspace{-3mm}
	\renewcommand{\arraystretch}{1.12}
	\setlength{\tabcolsep}{2.5pt}
	\begin{tabularx}{\textwidth}{@{}>{\raggedright\arraybackslash}p{2.7cm}>{\raggedright\arraybackslash}X*{5}{>{\centering\arraybackslash}p{1.85cm}}@{}}
		\toprule
		
		\textbf{Methodology} &
		\textbf{Representative studies} &
		\textbf{Continuous\newline spatial field} &
		\textbf{Arrival--\newline transport--\newline service balance} &
		\textbf{Minimum-\newline action field\newline reconstruction} &
		\textbf{Source-aware\newline material\newline balance} &
		\textbf{Comm.--comp.\newline density\newline scaling} \\
		
		\midrule
		Non-stationary queueing and fluid models &
		Queueing and fluid approximations \cite{GreenKolesar1991PSA,WangTipperBanerjee1996PSFFA,Garyfallos2025NeuraliNQ} &
		$\times$ & $\circ$ & $\times$ & $\times$ & $\times$ \\
		\addlinespace[2pt]
		Mean-field control models &
		HJB--FP and edge computing models \cite{LasryLions2007MFG,BensoussanFrehseYam2013MFG,MFGEdge2024TMC} &
		$\circ$ & $\circ$ & $\times$ & $\times$ & $\times$ \\
		\addlinespace[2pt]
		F-STSG field reconstruction &
		Non-stationary field modeling and reconstruction \cite{Dong2026FSTSG,Dong2026FSTSGIoTJ} &
		$\checkmark$ & $\circ$ & $\checkmark$ & $\circ$ & $\circ$ \\
		\addlinespace[2pt]
		Other continuum-field network models &
		Flux-aware provisioning and VDR \cite{Dong2026TMC,Dong2026VDR} &
		$\checkmark$ & $\circ$ & $\circ$ & $\circ$ & $\circ$ \\
		\addlinespace[2pt]
		CPN scheduling and mobility-aware control &
		Computing-aware scheduling, offloading, and migration \cite{Feng2025CaRCS,Li2025Spatiotemporal,Xie2025Priority,Ouyang2018FollowMe} &
		$\times$ & $\circ$ & $\times$ & $\times$ & $\times$ \\
		\addlinespace[2pt]
		Spatial routing and flow control &
		Geographic, gradient, and back-pressure methods \cite{KarpKung2000GPSR,Intanagonwiwat2000DirectedDiffusion,Luo2024PMPF,Mahfujul2024AugmentedBP} &
		$\circ$ & $\circ$ & $\circ$ & $\times$ & $\times$ \\
		\midrule
		\textbf{Proposed CPN RAD model} &
		\textbf{Non-conservative workload balance and constrained field reconstruction} &
		\textbf{$\checkmark$} &
		\textbf{$\checkmark$} &
		\textbf{$\checkmark$} &
		\textbf{$\checkmark$} &
		\textbf{$\checkmark$} \\
		\bottomrule
	\end{tabularx}

	\parbox{\textwidth}{	\vspace{2pt}\scriptsize\raggedright
		Note: $\checkmark$ denotes explicit treatment of the indicated feature, $\circ$ denotes a related component addressed under a different formulation, and $\times$ denotes a feature outside the stated scope of the cited studies. The comparison concerns the representative formulations rather than the full capabilities of each methodology. \rev{The proposed model combines these features under a CPN-specific non-conservative workload balance.} CPN: computing power network; FP: Fokker--Planck; HJB: Hamilton--Jacobi--Bellman; RAD: reaction-advection-diffusion; VDR: vorticity dissipation-based routing.
	}
	\vspace*{-5mm}
\end{table*}

\subsection{Contributions and Organization}\label{S1.2}

\rev{To address these gaps, we develop a continuum framework for CPN workload dynamics, with particular emphasis on spatial transport-field reconstruction under non-conservative workload constraints. The main contributions are summarized as follows:}
  
\begin{itemize}
	\item \textit{\rev{Non-Conservative Spatial Workload Modeling for CPNs:}} \rev{We formulate a RAD-based spatial workload balance that couples mobile computational demand with geographically distributed computing resources. Unlike conventional fluid queueing formulations that primarily track backlog evolution under specified arrival, service, and routing relationships, our model represents task generation, advective transport, diffusive load redistribution, and localized computation service within a common continuous field. Beyond this unified representation, the resulting global balance requires total workload accumulation to equal aggregate generation minus computation service under zero-flux boundaries. This provides a consistency condition linking spatial workload evolution to network-level task accounting.}
	
	\item \textit{\rev{Identifiability and Minimum-Action Reconstruction of Workload Transport:}} \rev{We show that the non-conservative RAD balance determines only the weighted divergence of the advective velocity, leaving its divergence-free component undetermined. Unlike transport optimization between prescribed distributions, our problem fixes the instantaneous workload density and the effective source determined by generation, diffusion, service, and temporal accumulation, and seeks an admissible velocity field consistent with these quantities. We resolve this nonuniqueness through a density-weighted minimum-action principle and derive the associated weighted Poisson equation. The weighted Hodge decomposition establishes that any admissible divergence-free addition increases the quadratic action without changing the workload balance. Together with the Neumann compatibility and existence--uniqueness conditions, this yields a well-defined minimum-action representative of the CPN transport field under the stated constraints.}
	
	\item \textit{\rev{Source-Aware Characterization of Local Workload Growth:}} \rev{We derive the task-compute flux and a material-balance identity that connects the reconstructed transport field to local workload evolution. Whereas queueing models describe backlog changes and velocity divergence characterizes only kinematic expansion or compression, the derived identity separates the contributions of advective compression, diffusive redistribution, task generation, and computation service. It shows that local transport compression alone is insufficient to establish workload growth: the complete balance of transport and source--sink terms determines the sign of the material derivative. This provides a spatial, source-aware characterization of instantaneous workload redistribution and accumulation.}
	
	\item \textit{\rev{Architecture-Dependent Communication-Computation Scaling:}} \rev{We separately analyze infrastructure densification under an explicit throughput and coordination-power model. The resulting scaling law identifies the conditions for a finite energy-efficiency-maximizing node density and shows that the linear static edge-power term cancels from the corresponding optimality condition. We further distinguish the density scaling induced by neighbor connectivity from that induced by synchronization frequency. The graph-level evaluation reveals different coordination-cost exponents for fixed-radius and fixed-outdegree architectures, showing why the quadratic case and its inverse-square-root optimizer cannot be applied universally. These results clarify how computing-node density, neighbor architecture, and synchronization policy jointly shape the modeled communication-computation tradeoff.}
\end{itemize}

\rev{The numerical evaluation complements these analytical contributions through controlled synthetic scenarios and finite-resource simulations driven by externally observed Internet-activity patterns from the Milan dataset. The latter examines the execution and state persistence of the proposed field-reconstruction framework under successive activity inputs, while retaining the distinction between communication-activity observations and actual computing-task workloads.}

The remainder of this paper is organized as follows. Section~\ref{S2} establishes the integrated CPN architecture and the non-conservative task density field.  Section~\ref{S3} presents the RAD-constrained minimum-action transport-field reconstruction and its weighted Poisson formulation.  Section~\ref{S4} derives the task-compute flux and instantaneous workload-evolution metrics. Section~\ref{S5} \rev{derives a conditional communication--computation infrastructure scaling relation}, followed by numerical validations in Section~\ref{S6}. Finally, Section~\ref{S7} concludes this paper.

\begin{table}[h]
	\vspace*{-4mm}
	\scriptsize
	\centering
	\caption{Summary of Key Mathematical Notations}
	\vspace*{-3mm}
	\label{tab:notations}
	\renewcommand{\arraystretch}{1.1} 
	\begin{tabular}{@{}p{0.20\columnwidth}p{0.65\columnwidth}@{}}
		\toprule
		\textbf{Symbol} & \textbf{Physical Meaning / Definition} \\
		\midrule

		$\Omega$ & Bounded macroscopic operational spatial domain \\
	    $\Psi_{\mathrm{C}}$ & Discrete random measure of computing infrastructure \\
		$k(\mathbf{x})$ & Distributed reaction rate field \\
		$\lambda(\mathbf{x},t)$ & Continuous task density field \\
		$\mathbf{v}(\mathbf{x},t)$ & Macroscopic advective velocity field \\
		$D(\mathbf{x})$ & Spatial diffusion coefficient (load balancing) \\
		$S(\mathbf{x},t)$ & Localized computational reaction sink \\
		$G_{\mathrm{eff}}(\mathbf{x},t)$ & Effective net task generation rate \\

		$\Phi(\mathbf{x},t)$ & RAD-constrained transport potential field \\
		$\mathbf{J}_{\mathrm{CPN}}$ & Task-compute flux \\
		$\mathcal{D}_{\mathrm{CPN}}$ & Effective computation divergence  \\
		$\frac{\mathrm{D}\lambda}{\mathrm{D}t}$ & Material derivative of task density \\

		$\lambda_c$ & Spatial density of edge computing nodes \\
		$\mathcal{W}_{\mathrm{CPN}}$ & Total network power density functional \\
		$P_{\mathrm{macro}}$ & Baseline power of centralized transport network \\
		$\mathcal{P}_{\mathrm{edge}}$ & Hardware static power per active edge node \\
		$\kappa_{\alpha}$ & Distributed coordination overhead coefficient \\ 
		$\eta_{\mathrm{CPN}}$ & Global network energy efficiency \\
		\bottomrule
	\end{tabular}
	\vspace*{-5mm}
\end{table}

\vspace*{-2mm}
\section{System Model}\label{S2}

\begin{figure*}[t]
	\vspace*{-1mm}
	\centering
	\includegraphics[width=0.8\textwidth]{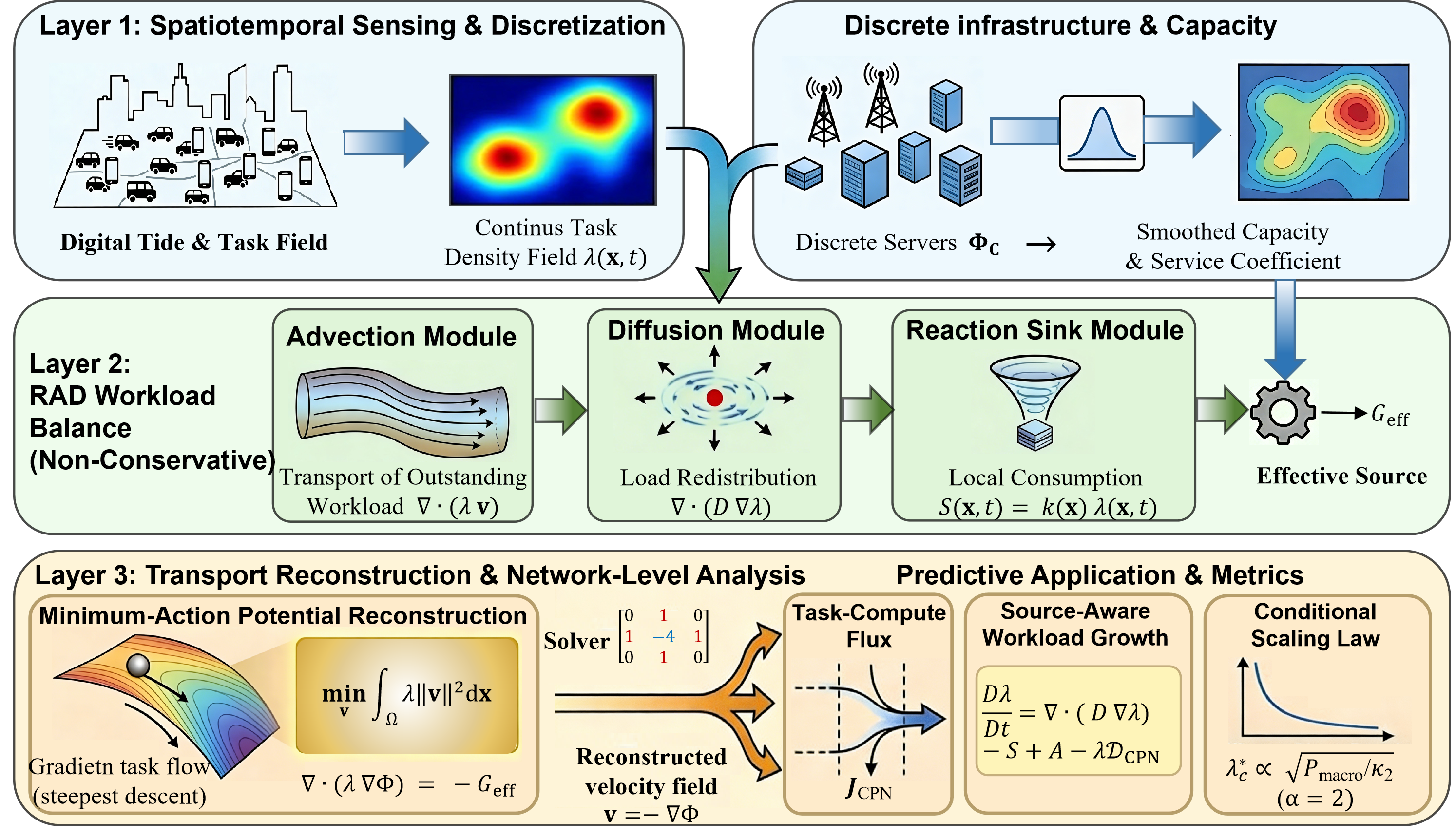}
	\vspace*{-4mm}
\caption{\rev{System architecture of the RAD-based CPN framework. The model couples continuous workload dynamics with discrete computing infrastructure through task generation, advection, diffusion, and localized computation service. The resulting effective source supports minimum-action transport-field reconstruction and source-aware workload characterization, while infrastructure coordination is examined through a conditional scaling model.}}
	\label{fig:system_model}
	\vspace{-5mm}
\end{figure*}

\rev{Operationally, a CPN contains geographically fixed edge servers and base stations, while the workload they serve changes as users generate requests, tasks are forwarded or offloaded, and servers execute computation. As illustrated in Fig.~\ref{fig:system_model}, we represent the infrastructure by a discrete spatial measure and the outstanding computational workload by a continuous density field. This field provides a macroscopic representation of aggregate outstanding workload across the operational region. The resulting workload balance is non-conservative because new requests add workload and computation removes it.}

\subsection{Network Skeleton: Computing Infrastructure as Discrete Measures}\label{S2.1}

We model the edge servers and base stations in the CPN as a discrete random measure $\Psi_{\mathrm{C}}$ deployed over a bounded spatial domain $\Omega \subset \mathbb{R}^d$, where $d$ denotes the spatial dimension:
\begin{equation}
	\Psi_{\mathrm{C}} = \sum_{i} \delta_{\mathbf{X}_i},
\end{equation}
where $\mathbf{X}_i \in \Omega$ denotes the fixed spatial coordinate of the $i$-th computing node, and $\delta_{\mathbf{x}}$ is the Dirac measure concentrated at a given point $\mathbf{x}$. In practical communication systems, the domain $\Omega$ represents a closed macroscopic operational region, such as a designated multi-tier edge computing cluster or a logically isolated network slice.

Unlike conventional communication network models that focus on connectivity, propagation, and transmission performance \cite{DongTCOM,DongJSAC,DongIoTJ,Dong2026Maritime}, each computing node at $\mathbf{X}_i$ in a CPN has a local computation capacity, denoted by $C_i$ and measured in floating-point operations per second (FLOPS).

\rev{To couple the discrete infrastructure with the continuous task field, we construct a spatially varying reaction coefficient $k(\mathbf{x})$ from the nominal computing-capacity distribution. Let $C_i^{\mathrm{grid}}=\sum_{m:\mathbf{X}_m\in\mathcal{V}_i}C_m$ denote the aggregate nominal computing capacity assigned to spatial cell $i$. We first apply a discrete Gaussian smoothing kernel to obtain}
\begin{equation}
	\rev{\widetilde C_i=\sum_{j=1}^{N_c}w_{ij}(\sigma_g)C_j^{\mathrm{grid}},\qquad
		\sum_{j=1}^{N_c}w_{ij}(\sigma_g)=1,}
\end{equation}
\rev{where $w_{ij}(\sigma_g)$ denotes the normalized discrete Gaussian weights and $\sigma_g$ is the smoothing standard deviation measured in grid cells. The smoothed capacity profile is then normalized by its spatial arithmetic mean, yielding}
\begin{equation}
	\rev{k_i=k_0\frac{\widetilde C_i}{\overline C},
		\qquad
		\overline C=\frac{1}{N_c}\sum_{j=1}^{N_c}\widetilde C_j,}
	\label{eq:reaction_coefficient}
\end{equation}
\rev{where $k_0>0$ (in $\mathrm{s}^{-1}$) specifies the baseline service time scale. The normalized ratio $\widetilde C_i/\overline C$ is dimensionless and determines only the relative spatial heterogeneity of the service coefficient, so the spatial arithmetic mean of $k_i$ equals $k_0$. In the controlled synthetic experiments in Section~\ref{S6}, we prescribe $k_0=0.1\,\mathrm{s}^{-1}$ as a scenario parameter rather than inferring it from absolute hardware capacity.}

\subsection{\rev{Continuum Approximation: The Task Density Field}}\label{S2.2}

\rev{In a large-scale CPN, user equipment generates discrete computational tasks. We represent the aggregate outstanding workload at the macroscopic observation scale through spatial coarse-graining, capturing regional workload evolution rather than individual per-server queue trajectories.}

\rev{Consequently, we define the task density field, denoted by $\lambda(\mathbf{x},t):\Omega\times\mathbb R^+\to\mathbb R_{\geq 0}$. This continuous scalar field quantifies the outstanding computational workload per unit area at location $\mathbf{x}$ and time $t$, measured in $\mathrm{FLOP}\,\mathrm{m}^{-2}$. The field is nonnegative and may vanish in regions without outstanding workload. Its spatiotemporal evolution forms the continuous operational state of the CPN, driven by task generation, mobility, routing, and edge processing.}

\subsection{Non-Conservative Kinematics: The RAD Equation}\label{S2.3}

A distinction of this formulation lies in the transport dynamics of the field $\lambda(\mathbf{x},t)$. In a conservative communication network, information demand is spatially conserved, satisfying the continuity equation $\partial_t \lambda + \nabla \cdot (\lambda \mathbf{v}) = 0$. However, in a CPN, tasks are explicitly consumed by the infrastructure and dynamically rerouted for load balancing.

To model this non-conservative evolution, we introduce the reaction-advection-diffusion (RAD) equation as the governing law for the CPN topology:
\begin{equation}
	\frac{\partial \lambda}{\partial t} + \underbrace{\nabla \cdot (\lambda \mathbf{v})}_{\text{Advection}} = \underbrace{\nabla \cdot (D(\mathbf{x}) \nabla \lambda)}_{\text{Diffusion}} - \underbrace{S(\mathbf{x},t)}_{\text{Reaction}} + \underbrace{A(\mathbf{x},t)}_{\text{Generation}}.
	\label{eq:rad_general}
\end{equation}
Eq. \eqref{eq:rad_general} decomposes the network dynamics into distinct physical mechanisms, balancing the aggregate rate of change in task backlog density (with dimension $[\mathrm{FLOP} \cdot \mathrm{m}^{-2} \cdot \mathrm{s}^{-1}]$):
\begin{itemize}
	\item \textit{Generation} $A(\mathbf{x},t)$: This term represents the continuous spatial arrival rate of new computational tasks driven by user mobility and application requests. It captures the digital tide and acts as the source of non-stationary network load.
	
	\item \textit{Advection} $\nabla \cdot (\lambda \mathbf{v})$: This term describes the directed transport of computational workload. The vector field $\mathbf{v}(\mathbf{x},t)$ represents the effective drift velocity, measured in $[\mathrm{m}\cdot\mathrm{s}^{-1}]$. It captures the combined effect of task-generator mobility and directed routing across the network.
	
	\item \textit{Diffusion} $\nabla \cdot (D(\mathbf{x}) \nabla \lambda)$: \rev{This term represents local load redistribution through short-range task offloading. The nonnegative coefficient $D(\mathbf{x})$, measured in $[\mathrm{m}^2\cdot\mathrm{s}^{-1}]$, is an effective macroscopic parameter describing the strength of this redistribution. It corresponds to a Fickian diffusion approximation when workload transfers are approximately proportional to local workload-density differences. Its relationship to observable workload transfers and discrete control parameters is established below.}
	
	\item \textit{Reaction} $S(\mathbf{x},t)$: This term models the local consumption of workload by edge computing resources. \rev{As a baseline continuum description of workload removal, we adopt a linear service model:}
	\begin{equation}\label{eq:linear_sink}
		S(\mathbf{x},t) = k(\mathbf{x})\lambda(\mathbf{x},t),
	\end{equation}
	where $k(\mathbf{x})$ denotes the effective local service coefficient. This model assumes that the service rate is proportional to the local workload density. Under severe congestion, it can be extended to account for hardware saturation through bounded-service functions.
\end{itemize}

\noindent\rev{\textit{Operational calibration of the diffusion coefficient.} To relate $D(\mathbf{x})$ to network operation, consider two neighboring cells $i$ and $j$, with workload densities $\lambda_i$ and $\lambda_j$, shared boundary length $\ell_{ij}$, and center-to-center distance $d_{ij}$. Let $F_{ij}(t)$ denote the signed workload-transfer rate attributable to local load-balancing reallocation from cell $i$ to cell $j$, measured in $\mathrm{FLOP}/\mathrm{s}$ and estimated from transfer records and associated task-workload information. Transfers caused by user mobility or explicitly directed forwarding are represented by the advective component and are excluded from this diffusion calibration. Under a local Fickian approximation, the transfer rate is}
\begin{equation}
	\rev{F_{ij}(t)\approx D_{ij}\frac{\ell_{ij}}{d_{ij}}\bigl(\lambda_i(t)-\lambda_j(t)\bigr),}
	\label{eq:diffusion_flux_calibration}
\end{equation}
\rev{where $D_{ij}\geq 0$ is the effective diffusion coefficient associated with the interface between the two cells. Given a calibration window $\mathcal{T}$, it can be estimated by nonnegative least squares:}
\begin{equation}
	\rev{\widehat D_{ij}=\arg\min_{D\geq 0}\sum_{t\in\mathcal{T}}\left[F_{ij}(t)-D\frac{\ell_{ij}}{d_{ij}}\bigl(\lambda_i(t)-\lambda_j(t)\bigr)\right]^2.}
	\label{eq:diffusion_calibration}
\end{equation}
\rev{For the scalar interface-wise estimate in \eqref{eq:diffusion_calibration}, algebraic identifiability requires
	\begin{equation}
		\sum_{t\in\mathcal{T}}
		\left[
		\frac{\ell_{ij}}{d_{ij}}
		\bigl(\lambda_i(t)-\lambda_j(t)\bigr)
		\right]^2>0.
	\end{equation}
	In the presence of measurement noise, reliable estimation further requires sufficient workload-gradient excitation relative to the transfer-measurement noise. Calibration should therefore use intervals in which local load balancing is active and the measured transfers are not dominated by capacity saturation or other directed forwarding operations. The estimated interface coefficients can be used directly in a finite-volume discretization. For the continuum analysis under Assumption~\ref{assum:thermodynamic_fields}, the corresponding field $D(\mathbf{x})$ is required to satisfy the stated regularity conditions. If the observed transfers do not follow an approximately linear density-gradient relation, a nonlinear or policy-specific transfer model is required instead.
	}

\rev{A direct mapping is also possible for a specified discrete load-balancing rule. On a regular grid with spacing $h$, consider the update}
\begin{equation}
	\rev{\lambda_i^{n+1}-\lambda_i^n
		=p\sum_{j\in\mathcal{N}_i}(\lambda_j^n-\lambda_i^n),}
	\label{eq:discrete_balancing_update}
\end{equation}
\rev{where $p$ is the dimensionless per-neighbor balancing gain, $\mathcal{N}_i$ is the set of neighboring cells, and $\Delta t$ is the control-update interval. Comparing this rule with the explicit finite-difference discretization of the diffusion equation gives}
\begin{equation}
	\rev{D=\frac{p h^2}{\Delta t},}
	\label{eq:diffusion_gain}
\end{equation}
\rev{for a uniform grid and a constant diffusion coefficient under the stated update rule. For a two-dimensional four-neighbor grid, $0\leq p\leq 1/4$ is a sufficient condition for the update to remain a convex combination of the current and neighboring densities. Thus, $D$ can be initialized from controller settings or estimated from observed workload transfers using \eqref{eq:diffusion_calibration}. This mapping is specific to the stated rule; other offloading policies require their own discrete-to-continuum calibration.}

\rev{\textit{Applicability and nonlinear extensions in MEC.} The baseline reaction model in \eqref{eq:linear_sink} represents an idealized proportional-service regime in which the workload removal rate increases linearly with the local task density. It does not explicitly impose the absolute processing limit of individual edge servers. To describe capacity saturation at the continuum level, let $\widetilde C_i$ denote the spatially smoothed aggregate processing capacity assigned to cell $i$, measured in $\mathrm{FLOP}\,\mathrm{s}^{-1}$, and let $a_i$ denote the area of that cell. A corresponding areal service-capacity field can be defined as $s_{\max,i}=\widetilde C_i/a_i$, measured in $\mathrm{FLOP}\,\mathrm{m}^{-2}\mathrm{s}^{-1}$. A bounded linear service model can then be written as}
\begin{equation}
	\rev{S(\mathbf{x},t)=
		\min\left\{
		k(\mathbf{x})\lambda(\mathbf{x},t),
		s_{\max}(\mathbf{x})
		\right\}.}
	\label{eq:bounded_service}
\end{equation}
\rev{This bounded closure provides a coarse-grained continuum extension for capacity-saturated regimes. In this paper, we retain the linear service law for the analytical RAD derivation, while the discrete finite-resource simulations in Section~\ref{S6} explicitly enforce per-server FCFS service, hard processing capacities, and finite queue buffers.}

\rev{By integrating these mechanisms into the RAD equation, the continuous spatial dynamics of the task field and the localized computation-service processes are represented within a unified partial differential equation. This balance equation provides the constraint for reconstructing the macroscopic transport field through the density-weighted minimum-action formulation in Section~\ref{S3}.}

\vspace*{-2mm}
\section{Field Reconstruction: The RAD-Constrained Transport Potential}\label{S3}

The RAD equation established in Section \ref{S2} describes the observable evolution of the task density field $\lambda(\mathbf{x},t)$. The macroscopic network load balancing is driven by the advective velocity field $\mathbf{v}(\mathbf{x},t)$. This section addresses the inverse problem of reconstructing the latent vector field $\mathbf{v}$ from the observable scalar fields and localized infrastructure capacities. To resolve this mathematical under-determination, we reconstruct the macroscopic velocity through a density-weighted minimum-action problem, with the associated scalar potential determined by a weighted Poisson equation.

\subsection{The Underdetermined Advective System}\label{sec:underdetermined_system}

We isolate the advective transport component from the governing RAD equation in \eqref{eq:rad_general}. Rearranging the terms yields a single scalar constraint on the macroscopic velocity field $\mathbf{v}(\mathbf{x},t)$:
\begin{equation}
	\nabla\! \cdot \!(\lambda(\mathbf{x},t) \mathbf{v}(\mathbf{x},t)) \!\!=\!\! \underbrace{\nabla \!\!\cdot\!\! (D(\mathbf{x}) \nabla \lambda) \!\!-\!\! S(\mathbf{x},t) \!\!+\!\! A(\mathbf{x},t) \!\!-\!\! \frac{\partial \lambda}{\partial t}}_{G_{\mathrm{eff}}(\mathbf{x},t)}\!.
	\label{eq:effective_generation}
\end{equation}
The right-hand side is defined as the effective net generation rate $G_{\mathrm{eff}}(\mathbf{x},t)$, which aggregates the local effects of autonomous diffusion, computational consumption, task generation, and temporal accumulation.

\rev{Recovering the $d$-dimensional vector field $\mathbf{v}(\mathbf{x},t)$ from the scalar quantity $G_{\mathrm{eff}}(\mathbf{x},t)$ in \eqref{eq:effective_generation} does not uniquely determine the velocity field. In particular, adding a component $\mathbf{v}_{\mathrm{rot}}$ satisfying $\nabla\cdot(\lambda\mathbf{v}_{\mathrm{rot}})=0$ leaves the weighted divergence constraint unchanged. Under the boundary conditions and admissible function space specified below, the minimum-action criterion selects the irrotational component by setting $\mathbf{v}_{\mathrm{rot}}=0$.  }

\subsection{Density-Weighted Minimum-Action Reconstruction}\label{sec:unified_potential_def}

To render the inverse problem well-posed, we apply a least-action principle inspired by the Benamou-Brenier dynamic formulation of optimal transport \cite{BenamouBrenier2000OT}. Rather than strictly defining source and target measures within a conservative Wasserstein space, we seek the specific velocity field that satisfies the non-conservative transport constraint in \eqref{eq:effective_generation} while minimizing the \rev{density-weighted quadratic transport functional}, defined as:
\begin{equation}
	\mathcal{E}(\mathbf{v}) = \int_{\Omega} \lambda(\mathbf{x},t) \|\mathbf{v}(\mathbf{x},t)\|^2 \,\mathrm{d}\mathbf{x}.
	\label{eq:energy_functional}
\end{equation}

\rev{Here, $\mathcal{E}$ defines a continuum quadratic transport action whose minimization selects a unique admissible velocity field under the RAD balance; it does not directly model electrical energy consumption or end-to-end queueing delay. The following conditions ensure uniform ellipticity of the weighted Poisson operator and well-posedness of the reconstruction.}

\begin{Assumption}\label{assum:regularity}
	\rev{The domain $\Omega\subset\mathbb{R}^d$ is bounded and connected with Lipschitz boundary. For each non-idle snapshot submitted to the potential solver, $\lambda(\cdot,t)\in C^1(\bar\Omega)$ and $0<\lambda_{\min}(t)\leq\lambda(\mathbf{x},t)\leq\lambda_{\max}(t)<\infty$. Admissible velocities satisfy $\lambda\mathbf{v}\in H(\operatorname{div};\Omega)$ and $(\lambda\mathbf{v})\cdot\mathbf{n}=0$ on $\partial\Omega$.}
\end{Assumption}

\rev{The weighted space $L^2_\lambda(\Omega)$ is therefore equivalent to $L^2(\Omega)$ for each such snapshot, with inner product $\langle\mathbf{u},\mathbf{w}\rangle_\lambda=\int_\Omega\lambda\mathbf{u}\cdot\mathbf{w}\,\mathrm{d}\mathbf{x}$. For the Milan implementation, the mass-preserving observation operator on the fixed connected 98-cell graph maps every nonzero nonnegative workload vector to a strictly positive reconstructed density, while fully idle states are skipped. In the lower-activity trace used for the snapshot-level sensitivity analysis, 963 of the 1,000 recorded states are non-idle, as detailed in Supplementary Section~S3. This result does not cover partially empty reconstructed domains, where uniform ellipticity may fail.}

\begin{Lemma}\label{lemma:hodge_decomposition}
	\rev{Under Assumption \ref{assum:regularity}, let $\mathbf{v}\in[L^2_{\lambda}(\Omega)]^d$ satisfy $\lambda\mathbf{v}\in H(\operatorname{div};\Omega)$ and $(\lambda\mathbf{v})\cdot\mathbf{n}=0$ on $\partial\Omega$. Then $\mathbf{v}$ admits the following weighted orthogonal decomposition} \cite{BenamouBrenier2000OT}:
	\begin{equation}
		\mathbf{v} = -\nabla \Phi + \mathbf{v}_{\mathrm{rot}},
	\end{equation}
	where $\Phi \in H^1(\Omega)/\mathbb{R}$ (i.e., uniquely determined up to an additive constant) is a scalar potential satisfying the homogeneous Neumann boundary condition $\lambda \nabla \Phi \cdot \mathbf{n} = 0$ on $\partial \Omega$. The component $\mathbf{v}_{\mathrm{rot}} \in [L^2_{\lambda}(\Omega)]^d$ is a solenoidal vector field satisfying the weighted divergence-free condition $\nabla \cdot (\lambda \mathbf{v}_{\mathrm{rot}}) = 0$ in the weak sense, and the no-penetration condition $\lambda \mathbf{v}_{\mathrm{rot}} \cdot \mathbf{n} = 0$ on $\partial \Omega$. Consequently, the density-weighted quadratic transport functional admits the orthogonal decomposition:
	\begin{equation}
		\mathcal{E}(\mathbf{v}) = \int_{\Omega} \lambda \|\nabla \Phi\|^2 \,\mathrm{d}\mathbf{x} + \int_{\Omega} \lambda \|\mathbf{v}_{\mathrm{rot}}\|^2 \,\mathrm{d}\mathbf{x}.
	\end{equation}
\end{Lemma}

\begin{proof}
	\rev{The weighted divergence constraint gives the Neumann problem $\nabla\cdot(\lambda\nabla\Phi)=-\nabla\cdot(\lambda\mathbf{v})$. Uniform positivity of $\lambda$ makes its bilinear form coercive on $H^1(\Omega)/\mathbb{R}$. The residual field $\mathbf{v}_{\mathrm{rot}}=\mathbf{v}+\nabla\Phi$ is weighted divergence-free and has zero normal trace. Integration by parts therefore makes it orthogonal to $\nabla\Phi$, yielding the stated orthogonal decomposition of the quadratic transport functional. The detailed weak-form argument is provided in Supplementary Section~S1 (Proof of Lemma~1).}
\end{proof}

\rev{For a fixed density field, effective source, boundary conditions, and admissible class, the minimum-action velocity field is the potential flow $\mathbf{v}(\mathbf{x},t)=-\nabla\Phi(\mathbf{x},t)$. Under the weighted orthogonal decomposition, any nonzero admissible $\mathbf{v}_{\mathrm{rot}}$ increases the quadratic transport functional while leaving the weighted divergence constraint unchanged. The potential $\Phi(\mathbf{x},t)$ is the RAD-constrained transport potential defined in Definition~\ref{def:unified_potential}.}

\begin{Definition}\label{def:unified_potential}
\rev{	The RAD-constrained transport potential $\Phi(\mathbf{x},t)$ is the scalar potential associated with the density-weighted minimum-action reconstruction. It is determined, up to an additive constant, by the weighted Poisson equation \eqref{eq:poisson_CPN} subject to the no-flux boundary condition $\lambda\nabla\Phi\cdot\mathbf{n}=0$ on $\partial\Omega$. Task generation, diffusion, computation service, and temporal workload variation influence $\Phi$ through the effective source term $G_{\mathrm{eff}}$, rather than through an assumed additive decomposition of independent communication and computation potentials. Its additive constant is fixed through a numerical gauge condition, which does not affect the reconstructed velocity field. Since $\mathbf{v}=-\nabla\Phi$ has units of $\mathrm{m}\,\mathrm{s}^{-1}$, $\Phi$ has units of $\mathrm{m}^{2}\,\mathrm{s}^{-1}$.}
\end{Definition}

\rev{In practice, the local service coefficient can be estimated from completed workload and observed workload density. For cell $i$, define}
\begin{equation}
	\rev{\widehat S_i(t)=
		\frac{\sum_{p\in\mathcal C_i(t,t+\Delta t)}w_p}
		{|\mathcal V_i|\Delta t},
		\qquad
		\widehat k_i(t)=\frac{\widehat S_i(t)}
		{\overline\lambda_i(t)}.}
\end{equation}
\rev{Let $r_i=\widetilde C_i/\overline C$ denote the normalized capacity profile in \eqref{eq:reaction_coefficient}. The baseline coefficient can then be estimated over cells with sufficiently positive workload density by}
\begin{equation}
	\rev{\widehat k_0=
		\frac{\sum_{i\in\mathcal I}\omega_i r_i\widehat k_i}
		{\sum_{i\in\mathcal I}\omega_i r_i^2},}
\end{equation}
\rev{where $\mathcal I$ contains valid calibration cells and $\omega_i$ denotes their reliability weights. In the present synthetic experiments, $k_0=0.1\,\mathrm{s}^{-1}$ is prescribed rather than calibrated from operational MEC measurements.}

\begin{remark}
	\rev{Spatial Gaussian smoothing and temporal EWMA filtering may be used to reduce observation noise in practical implementations. Their effectiveness depends on the sampling interval, filter parameters, and telemetry delay.}
\end{remark}

\subsection{The Governing Elliptic PDE for CPN Transport}\label{sec:governing_pde}

Substituting the irrotational field $\mathbf{v} = -\nabla \Phi$ into the effective advection constraint in \eqref{eq:effective_generation} yields the governing partial differential equation for the CPN state:
\begin{equation}
	\nabla \cdot (\lambda(\mathbf{x},t) \nabla \Phi(\mathbf{x},t)) = - G_{\mathrm{eff}}(\mathbf{x},t).
	\label{eq:poisson_CPN}
\end{equation}
Expanding $G_{\mathrm{eff}}(\mathbf{x},t)$, we obtain the complete non-homogeneous elliptic equation:
\begin{equation}
	\nabla \cdot (\lambda \nabla \Phi) = \frac{\partial \lambda}{\partial t} + S(\mathbf{x},t) - A(\mathbf{x},t) - \nabla \cdot (D(\mathbf{x}) \nabla \lambda).
	\label{eq:poisson_expanded}
\end{equation}
To rigorously establish the well-posedness of this macroscopic system, we explicitly define the regularity and boundary conditions for the thermodynamic fields.

\begin{Assumption} \label{assum:thermodynamic_fields}
	\rev{In addition to Assumption~\ref{assum:regularity}, we impose the following conditions on the diffusion and source fields:}
	\begin{enumerate}
		\item The spatial diffusion coefficient satisfies $D(\mathbf{x}) \in C^1(\bar{\Omega})$ and $D(\mathbf{x}) \ge 0$.
		\item The task density field satisfies the homogeneous Neumann boundary condition $\nabla \lambda \cdot \mathbf{n} = 0$ on $\partial \Omega$, ensuring no diffusive task leakage across the network boundary.	\item \rev{The diffusion flux satisfies $D\nabla\lambda\in H(\mathrm{div};\Omega)$, and the fields $A(\mathbf{x},t)$, $S(\mathbf{x},t)$, and $\partial_t\lambda$ belong to $L^2(\Omega)$, ensuring $G_{\mathrm{eff}}\in L^2(\Omega)$.}
	\end{enumerate}
\end{Assumption}

\begin{Theorem} \label{Theorem_CPN_Existence}
	Under Assumptions \ref{assum:regularity} and \ref{assum:thermodynamic_fields}, consider the Neumann boundary value problem governed by \eqref{eq:poisson_expanded} subject to $\lambda \nabla \Phi \cdot \mathbf{n} = 0$ on $\partial \Omega$. A weak solution $\Phi \in H^1(\Omega)$ exists, and is unique up to an additive constant, if and only if the system satisfies the global compatibility condition:
	\begin{equation}
		\frac{\mathrm{d}}{\mathrm{d}t} \int_{\Omega} \lambda(\mathbf{x},t) \,\mathrm{d}\mathbf{x} = \int_{\Omega} A(\mathbf{x},t) \,\mathrm{d}\mathbf{x} - \int_{\Omega} S(\mathbf{x},t) \,\mathrm{d}\mathbf{x}.
		\label{eq:compatibility}
	\end{equation}
\end{Theorem}

\begin{proof}
	\rev{The weighted Neumann operator is uniformly elliptic under Assumption~\ref{assum:regularity}, and its null space consists of constants. The Fredholm compatibility condition is therefore $\int_\Omega G_{\mathrm{eff}}\,\mathrm{d}\mathbf{x}=0$. Integrating \eqref{eq:poisson_expanded} and applying the no-diffusive-flux boundary condition gives \eqref{eq:compatibility}. Uniqueness up to an additive constant follows from coercivity on $H^1(\Omega)/\mathbb{R}$. Full details are given in Supplementary Section~S1 (Proof of Theorem~1).}
\end{proof}

\begin{remark}
	\rev{The elliptic PDE \eqref{eq:poisson_expanded} incorporates the computation-removal model through $G_{\mathrm{eff}}$. Replacing an idealized linear sink with a hard-clipped saturation model therefore changes the source term and may change the reconstructed potential. For the homogeneous Neumann problem, solvability still requires the compatibility condition \eqref{eq:compatibility}. A change in the local sink does not, by itself, imply a local increase in $\Phi$ or guarantee redirection toward unsaturated servers. Such behavior depends on the resulting field, network topology, server reachability, and discrete routing rules.}
	
	Furthermore, the generative-dissipative nature of the CPN differs from the strict mass conservation assumed in classical Monge-Kantorovich optimal transport. The irrotational field $\mathbf{v}=-\nabla\Phi$ is obtained through the weighted Hodge reconstruction under the stated constraints. The exact metric geometry of this non-conservative system, including possible connections to Unbalanced Optimal Transport, is left for future work.
\end{remark}
\vspace*{-2mm}
\section{\rev{Field-Theoretic Metrics and Material Balance}}\label{S4}

\rev{The RAD-constrained reconstruction in Section \ref{S3} provides a velocity field consistent with the specified task-density balance and boundary conditions. This section derives the task-compute flux and an instantaneous material-growth criterion from the reconstructed field.}

\subsection{Task-Compute Flux Dynamics}\label{sec:metrics_flux}

In a conservative communication network, the information flux represents the standard advection of data. In a CPN, the task-compute flux quantifies the directed transport of computational demand under the reconstructed macroscopic velocity field. This field is constrained by the non-conservative workload balance, with task generation, diffusion, and computation service jointly entering through the effective source term $G_{\mathrm{eff}}$.

\begin{Definition}\label{def:task_compute_flux}
	The task-compute flux, denoted by $\mathbf{J}_{\mathrm{CPN}}(\mathbf{x},t)$, is defined as the product of the instantaneous task density and the minimum-action advective velocity field:
	\begin{equation}
		\mathbf{J}_{\mathrm{CPN}}(\mathbf{x},t) \triangleq \lambda(\mathbf{x},t) \mathbf{v}(\mathbf{x},t) = - \lambda(\mathbf{x},t) \nabla \Phi(\mathbf{x},t).
	\end{equation}
\end{Definition}

\rev{The vector field $\mathbf{J}_{\mathrm{CPN}}$ represents macroscopic advective workload transport rather than individual task trajectories. Integrating its normal component over a spatial interface yields the modeled net advective workload-transfer rate, measured in $\mathrm{FLOP}\,\mathrm{s}^{-1}$. Realized discrete transfers also depend on network topology, link capacities, and forwarding decisions.}

\begin{Proposition}\label{Prop_CPN_Boundary_Flux}
	Let $\mathcal{B}$ be a $(d-1)$-dimensional geometric boundary separating two distinct edge computing clusters, with an outward-pointing normal vector $\mathbf{n}$. The instantaneous rate of computational task migration across $\mathcal{B}$, denoted by $M_{\mathcal{B}}(t)$, is determined by the surface integral:
	\begin{equation}
		M_{\mathcal{B}}(t) = \int_{\mathcal{B}} \mathbf{J}_{\mathrm{CPN}}(\mathbf{x},t) \cdot \mathbf{n} \,\mathrm{d}\sigma,
	\end{equation}
	where $\mathrm{d}\sigma$ denotes the $(d-1)$-dimensional surface measure.
\end{Proposition}

The boundary integral in Proposition~\ref{Prop_CPN_Boundary_Flux} gives the instantaneous net advective workload transfer across the selected cluster boundary. As in kinetic handover analysis \cite{Dong2026Handover}, a signed net flux does not determine the total bidirectional transfer across an interface.

\begin{remark} 
While the task-compute flux $\mathbf{J}_{\mathrm{CPN}}$ defines a continuous vector field, practical CPN orchestration requires discrete next-hop routing decisions. This mapping is achieved by projecting the evaluated potential field $\Phi(\mathbf{x},t)$ onto the underlying discrete network graph. To prevent routing oscillations and accommodate numerical discretization errors or localized flat regions, we enforce a strict potential drop tolerance $\epsilon>0$. 	\rev{Since $\Phi$ has units of $\mathrm{m}^2\,\mathrm{s}^{-1}$, $\epsilon$ is expressed in the same units and acts as a numerical pruning threshold rather than a physical service or delay parameter. Specifically, a discrete node $i$ located at $\mathbf{X}_i$ defines its set of eligible forwarding neighbors as $\mathcal{N}_i^*(\epsilon)=\{j\in\mathcal{N}_i\mid\Phi(\mathbf{X}_i)-\Phi(\mathbf{X}_j)>\epsilon\}$.}
	
	The traffic splitting probability $P_{i \to j}$ is then deterministically normalized across this eligible set:
	\begin{equation}
		P_{i \to j} \!= \!
		\begin{cases}
			\!\!\frac{(\Phi(\mathbf{X}_i) - \Phi(\mathbf{X}_j)) \!/\! \|\mathbf{X}_i - \mathbf{X}_j\|}{\sum_{k \in \mathcal{N}_i^*(\epsilon)} (\Phi(\mathbf{X}_i) - \Phi(\mathbf{X}_k)) \!/\! \|\mathbf{X}_i - \mathbf{X}_k\|}, &\!\!\!\! \text{if }\! j \!\in\! \mathcal{N}_i^*\!(\epsilon), \\
			0, &\!\!\! \text{otherwise}.
		\end{cases}
	\end{equation}
	\rev{When $\mathcal{N}_i^*(\epsilon)=\emptyset$, no descending neighbor is available under the potential-drop rule, and task handling falls back to local server availability or an auxiliary routing rule.} Crucially, by restricting forwarding exclusively to edges with a strictly positive potential drop exceeding $\epsilon$, equal-potential ties and numerical jitters are deterministically pruned.
\end{remark}

\rev{Under a fixed potential snapshot, each selected edge has a strictly decreasing potential, so the induced directed forwarding graph is acyclic. Reaching a server with available capacity and avoiding revisits across time-varying potential snapshots require separate operational rules.}
\subsection{Effective Computation Divergence and the Material Derivative}\label{sec:metrics_divergence}

\rev{To characterize instantaneous workload evolution in the continuum model, we examine the divergence of the reconstructed advective field together with the generation, diffusion, and service terms in the RAD equation. The effective computation divergence describes the local expansion or compression of the macroscopic transport field. A negative value indicates local kinematic compression, whereas a positive value indicates expansion. However, neither sign alone determines whether the workload density increases or decreases. This requires the complete material-balance relation derived below, which accounts for all local source, transport, and service contributions.}

\begin{Definition}\label{def:effective_divergence}
	The effective computation divergence, denoted by $\mathcal{D}_{\mathrm{CPN}}(\mathbf{x},t)$, is mathematically defined as the spatial divergence of the minimum-action advective velocity field:
	\begin{equation}
		\mathcal{D}_{\mathrm{CPN}}(\mathbf{x},t) \triangleq \nabla \cdot \mathbf{v}(\mathbf{x},t).
	\end{equation}
\end{Definition}

\rev{We express the RAD balance in the Lagrangian frame to relate the velocity divergence to the instantaneous rate of change of workload density experienced along the macroscopic transport field.}

\begin{Proposition}\label{Prop_CPN_Material_Derivative}
	In a non-conservative CPN governed by the RAD equation in \eqref{eq:rad_general}, the effective computation divergence satisfies the following localized balance condition:
\begin{equation}
	\lambda \mathcal{D}_{\mathrm{CPN}} = \nabla \cdot (D(\mathbf{x}) \nabla \lambda) - S(\mathbf{x},t) + A(\mathbf{x},t) - \frac{\mathrm{D}\lambda}{\mathrm{D}t},
\end{equation}
	where $\frac{\mathrm{D}\lambda}{\mathrm{D}t} \triangleq \frac{\partial \lambda}{\partial t} + \mathbf{v} \cdot \nabla \lambda$ is the material derivative, representing the time rate of change of the task density as observed by a fluid element moving with the advective flow.
\end{Proposition}

\begin{proof}
	Applying the vector calculus identity $\nabla \cdot (\lambda \mathbf{v}) = \lambda (\nabla \cdot \mathbf{v}) + \mathbf{v} \cdot \nabla \lambda$ to the governing RAD equation in \eqref{eq:rad_general} yields:
\begin{equation}
	\frac{\partial \lambda}{\partial t} \!+\! \mathbf{v} \cdot \nabla \lambda \!+\! \lambda (\nabla \cdot \mathbf{v}) \!=\! \nabla \!\cdot\! (D(\mathbf{x}) \nabla \lambda) \!-\! S(\mathbf{x},t) \!+\! A(\mathbf{x},t).
\end{equation}
	Substituting the definitions of the material derivative $\frac{\mathrm{D}\lambda}{\mathrm{D}t}$ and the divergence $\mathcal{D}_{\mathrm{CPN}}$ isolates $\lambda \mathcal{D}_{\mathrm{CPN}}$ on the left-hand side, completing the proof.
\end{proof}

\subsection{\rev{Instantaneous Material-Growth Criterion}}
\label{sec:queueing_stability}

\rev{By Proposition~\ref{Prop_CPN_Material_Derivative},	a nonpositive material derivative $\mathrm{D}\lambda/\mathrm{D}t\le0$ is equivalent to the following instantaneous local balance inequality:}
\begin{equation}
	\underbrace{- \lambda \mathcal{D}_{\mathrm{CPN}}}_{\text{Advective compression}} \!\!+ \underbrace{\nabla \cdot (D \nabla \lambda)}_{\text{Diffusive influx}} \!\!
	+ \underbrace{A(\mathbf{x},t)}_{\text{Local generation}} \!\le \!\underbrace{S(\mathbf{x},t)}_{\text{Reaction sink}}\!\!\!.
	\label{eq:stability_criterion}
\end{equation}

\begin{remark}
	\rev{The inequality is an algebraic restatement of $\mathrm{D}\lambda/\mathrm{D}t\leq0$ along the reconstructed velocity field. It therefore does not, by itself, provide predictive information beyond the RAD balance. A violation indicates instantaneous material growth, not necessarily future queue saturation, which also depends on existing backlog, subsequent arrivals, finite service capacities, and buffer limits. Its predictive usefulness must be evaluated separately against queue-based indicators.}
\end{remark}

\subsection{\rev{Procedure for Evaluating Instantaneous Material Growth}}
\label{sec:operational_workflow}

\rev{Given workload-density, task-arrival, service, and workload-transfer observations, the procedure constructs the effective source term, solves the weighted Poisson equation, and evaluates the resulting task-compute flux and instantaneous material-growth field. Algorithm~\ref{alg:vdr_workflow} summarizes the procedure.}

\begin{algorithm}[htbp]
	\scriptsize
\caption{\rev{Procedure for Evaluating Instantaneous Material Growth}}
	\label{alg:vdr_workflow}
	\begin{algorithmic}[1]
		\State \textbf{Input:} Workload-density observations $\lambda(\mathbf{x},t)$, task-arrival field $A(\mathbf{x},t)$, service coefficient $k(\mathbf{x})$, neighboring-cell workload-transfer counters $F_{ij}$, neighbor geometry, and control-update interval $\Delta t$.
		\State \textbf{Output:} Instantaneous material-growth indicator map $W(\mathbf{x},t)$.
		
		\State \textbf{Step 1: State Estimation}
		\State Estimate temporal derivative $\partial_t \lambda$ and spatial gradient $\nabla \lambda$ using finite difference or smoothing kernels.
		\State Evaluate localized computational reaction sink $S(\mathbf{x},t)$ based on $k(\mathbf{x})$ and $\lambda(\mathbf{x},t)$.
		\State Estimate or update $D(\mathbf{x})$ from $F_{ij}$ and the corresponding density differences using \eqref{eq:diffusion_calibration}; if applicable, initialize it using \eqref{eq:diffusion_gain}.
		\State Calculate $G_{\mathrm{eff}} \leftarrow \nabla\cdot(D\nabla\lambda)-S(\mathbf{x},t)+A(\mathbf{x},t)-\partial_t\lambda$.
		\State Check $\int_\Omega G_{\mathrm{eff}}\,\mathrm{d}\mathbf{x}=0$; solve the Neumann problem only when the compatibility condition is satisfied.
		
		\State \textbf{Step 2: Field Reconstruction (Inverse Problem)}
		\State Solve the Neumann boundary value problem over domain $\Omega$: \\
		$\nabla \cdot (\lambda \nabla \Phi) = -G_{\mathrm{eff}}$, subject to $\lambda \nabla \Phi \cdot \mathbf{n} = 0$ on $\partial \Omega$.
		
		\State \textbf{Step 3: Kinematic Metric Evaluation}
		\State Compute minimum-action advective velocity: $\mathbf{v} \leftarrow -\nabla \Phi$.
		\State Compute task-compute flux: $\mathbf{J}_{\mathrm{CPN}} \leftarrow \lambda \mathbf{v}$.
		\State Compute effective computation divergence: $\mathcal{D}_{\mathrm{CPN}} \leftarrow \nabla \cdot \mathbf{v}$.
		
	\State \textbf{Step 4: Material-Growth Evaluation}
	\For{each spatial coordinate $\mathbf{x} \in \Omega$}
	\If{$-\lambda\mathcal{D}_{\mathrm{CPN}}+\nabla\cdot(D\nabla\lambda)+A(\mathbf{x},t)>S(\mathbf{x},t)$}
	\State Set $W(\mathbf{x},t)\leftarrow 1$ \Comment{Positive material growth}
	\Else
	\State Set $W(\mathbf{x},t)\leftarrow 0$ \Comment{Nonpositive material growth}
	\EndIf
	\EndFor
	
	\vspace{1.5mm} 
	\State \Return $W(\mathbf{x},t)$
	\end{algorithmic}
\end{algorithm}

\vspace*{-2mm}
\section{Asymptotic Scaling Laws for Computing Power Networks}\label{S5}

 The field-level metrics derived in Section IV characterize instantaneous workload transport and material growth. We further examine the trade-off between edge computing capacity and network coordination overhead as infrastructure density increases, and derive a model-based energy-efficiency optimizer under the assumptions specified below. 

\subsection{Thermodynamic Energy Functional and Units}\label{sec:scaling_functional}

Let $\lambda_c$ denote the homogeneous spatial density of the edge computing infrastructure $\Psi_{\mathrm{C}}$, with units of $[\mathrm{nodes} \cdot \mathrm{m}^{-2}]$. \rev{The aggregate areal computing throughput is approximated as $\mathcal{T}_{\mathrm{CPN}}(\lambda_c) \approx \lambda_c \bar{C}_{\mathrm{edge}}$, where $\bar{C}_{\mathrm{edge}}$ is the average processing capacity per node, expressed in $[\mathrm{FLOPS} \cdot \mathrm{node}^{-1}]$. This approximation assumes sufficient demand and no dominant communication bottleneck, so that additional computing capacity can be utilized.}

To sustain this distributed computing capacity, the network incurs a composite energetic cost. Let $\mathcal{W}_{\mathrm{CPN}}(\lambda_c)$ be the total network power density functional, measured in $[\mathrm{W} \cdot \mathrm{m}^{-2}]$. We model this functional by decomposing the thermodynamic costs into three distinct physical components:
\begin{equation}
	\mathcal{W}_{\mathrm{CPN}}(\lambda_c) = P_{\mathrm{macro}} + \mathcal{P}_{\mathrm{edge}} \lambda_c + \kappa_{\alpha} \lambda_c^\alpha,
	\label{eq:cost_functional}
\end{equation}
where $\alpha > 1$ is the coordination scaling exponent. These components are defined as follows:
\begin{itemize}
	\item $P_{\mathrm{macro}}$, expressed in $[\mathrm{W} \cdot \mathrm{m}^{-2}]$, represents the baseline power dissipation of the centralized cloud and the macro-cellular transport network, which operates independently of the edge density.
	\item $\mathcal{P}_{\mathrm{edge}}$, expressed in $[\mathrm{W} \cdot \mathrm{node}^{-1}]$, accounts for the hardware static power consumed by deploying an active edge computing node, including cooling and baseline maintenance. The product $\mathcal{P}_{\mathrm{edge}} \lambda_c$ yields the linear aggregate static power density.
	\item $\kappa_{\alpha}$, expressed in $[\mathrm{W} \cdot \mathrm{m}^{2(\alpha-1)} \cdot \mathrm{node}^{-\alpha}]$, characterizes the non-linear coordination overhead required to synchronize the distributed network. The power-law scaling for $\alpha > 1$ captures the escalating signaling burden induced by inter-node state exchanges as the network densifies.
\end{itemize}

We define the CPN energy efficiency as the ratio of the processed task throughput to the total thermodynamic cost: $\eta_{\mathrm{CPN}}(\lambda_c) = \mathcal{T}_{\mathrm{CPN}}(\lambda_c) / \mathcal{W}_{\mathrm{CPN}}(\lambda_c)$.

\subsection{Generalized Comm-Comp Scaling Law}\label{sec:scaling_law_derivation}

\rev{Under the adopted linear-throughput and power-law coordination-cost assumptions, we derive the infrastructure density that maximizes the modeled energy efficiency.}

\begin{Proposition}\label{Prop_CPN_Scaling}
	\rev{Assume 
			$\mathcal{T}_{\mathrm{CPN}}	=\bar C_{\mathrm{edge}}\lambda_c$ 
			and	
		$\mathcal{W}_{\mathrm{CPN}}	=P_{\mathrm{macro}}	+\mathcal P_{\mathrm{edge}}\lambda_c+\kappa_\alpha\lambda_c^\alpha$, where $P_{\mathrm{macro}}>0$,
		$\bar C_{\mathrm{edge}}>0$,	$\mathcal P_{\mathrm{edge}}\ge0$, $\kappa_\alpha>0$, and $\alpha>1$. For $\lambda_c>0$, the modeled energy efficiency
		has a unique global maximizer:}
	\begin{equation}\label{eq:generalized_scaling_law}
		\lambda_c^* = \left( \frac{P_{\mathrm{macro}}}{(\alpha-1)\kappa_{\alpha}} \right)^{1/\alpha}.
	\end{equation}
\end{Proposition}

\begin{proof}
	\rev{Differentiating $\eta_{\mathrm{CPN}}=\bar C_{\mathrm{edge}}\lambda_c/\mathcal W_{\mathrm{CPN}}$ gives}
	\begin{equation}
		\frac{\mathrm{d}\eta_{\mathrm{CPN}}}{\mathrm{d}\lambda_c}
		=
		\frac{\bar C_{\mathrm{edge}}\left[P_{\mathrm{macro}}-(\alpha-1)\kappa_\alpha\lambda_c^\alpha\right]}
		{\mathcal W_{\mathrm{CPN}}(\lambda_c)^2}.
	\end{equation}
	\rev{The linear hardware-power term cancels. Since $P_{\mathrm{macro}}>0$, $\kappa_\alpha>0$, and $\alpha>1$, the numerator is strictly decreasing from a positive value to a negative value and has exactly one positive zero, given by \eqref{eq:generalized_scaling_law}. Thus, the efficiency increases before $\lambda_c^*$ and decreases afterward, establishing a unique global maximum.}
\end{proof}

\begin{remark}
	\rev{The coordination exponent $\alpha$ depends on the neighbor topology and synchronization policy. For a bounded-degree graph, the number of active links per unit area scales as $\lambda_c$. If the per-link update frequency also scales as $\lambda_c$, the aggregate coordination rate scales as $\lambda_c^2$. With approximately density-independent energy per update, this gives $\alpha=2$ for coordination power. The underlying frequency-scaling assumption is explained in Section~\ref{sec:calibrating_kappa}; this quadratic case is not universal, and its closed-form specialization is summarized in Supplementary Section~S5.}
\end{remark}

\subsection{Coordination Scaling Under Neighbor-Graph Assumptions}\label{sec:calibrating_kappa}

\rev{For a bounded-degree neighbor graph, the number of active directed synchronization links per unit area scales proportionally to $\lambda_c$. Under the regular-grid diffusion discretization in Section~II, $D=ph^2/\Delta t$, where $h$ is the characteristic neighbor spacing and $p$ is the per-neighbor balancing gain. In two dimensions, $h^2\propto1/\lambda_c$. Therefore, for fixed $D$ and $p$, the per-link update frequency satisfies}
\begin{equation}
	\rev{
		f_{\mathrm{sync}}=\frac{1}{\Delta t}
		=\frac{D}{ph^2}
		\propto\lambda_c.
	}
\end{equation}
\rev{Identifying the regular-grid load-balancing interval $\Delta t$ with the per-link synchronization interval is an implementation assumption. Under this policy and approximately density-independent energy per update, the aggregate coordination power scales as $\lambda_c^2$ for a bounded-degree neighbor graph, giving $\alpha=2$.}

\rev{A separate graph-level experiment at a fixed 2\,Hz synchronization frequency isolates the role of neighbor topology. Fixed-radius connectivity exhibits approximately quadratic growth in both message count and modeled coordination energy (exponents 2.003 and 2.0013), whereas four-neighbor fixed-outdegree connectivity confines message scaling to linear growth (1.000) and yields a sublinear effective energy exponent (0.86035) over the tested density range. These results confirm that superlinear coordination overhead depends on the interplay between neighbor architecture and synchronization policy, as detailed in Supplementary Section~S4-C.}

\vspace*{-2mm}
\section{Numerical Validations}\label{S6}

\rev{We evaluate the RAD reconstruction using controlled synthetic fields and finite-resource simulations driven by the Milan Internet-activity proxy \cite{MilanData}. Synthetic fields provide prescribed reference scenarios for the reconstruction and kinematic comparisons; the Milan data provide external activity patterns for the separate finite-resource evaluation.}

\subsection{Scenario and System Modeling}\label{sec:sim_modeling}
\rev{The illustrative system and workload parameters for the controlled kinematic comparison are summarized in Table~\ref{tab:sim_parameters}. Heterogeneous server capacities are smoothed to construct $k(\mathbf{x})$ with a prescribed baseline service rate $k_0=0.1\,\mathrm{s}^{-1}$. The synthetic workload profile consists of a positive uniform background superimposed with two Gaussian hotspots. For this prescribed dual-hotspot snapshot, the local generation and computation-service fields are matched pointwise, $A(\mathbf{x},t)=S(\mathbf{x},t)$. This controlled source--sink-balanced setting allows the transport-field reconstruction to be examined under a prescribed workload distribution while maintaining strictly positive density over $\Omega$. The diffusion coefficients are $D=20\,\mathrm{m}^2/\mathrm{s}$ for the kinematic comparison and $D=3\,\mathrm{m}^2/\mathrm{s}$ for the subsequent finite-resource simulations; both are prescribed scenario parameters.}

\begin{table}[h]
	\vspace*{-3mm}
	\scriptsize
	\centering
	\caption{\rev{Illustrative System and Workload Parameters}}
	\vspace*{-3mm}
	\label{tab:sim_parameters}
	\renewcommand{\arraystretch}{1.1}
	\begin{tabularx}{\linewidth}{@{}
			>{\raggedright\arraybackslash}X
			>{\raggedright\arraybackslash}p{0.40\linewidth}
			@{}}
		\toprule
		\textbf{Parameter} & \textbf{Value / Setting} \\
		\midrule
		\multicolumn{2}{@{}l}{\textbf{Spatiotemporal Domain \& Infrastructure}} \\
		{Domain, Grid Spacing, and Model Time Step ($L \times L$, $\Delta x$, $\Delta t$)}
		& 1000$\times$1000 m$^2$, 16.7 m, 0.1 s \\
		Capacity smoothing kernel ($\sigma$)
		& 100 m (6.0 grid cells) \\
		Average edge capacity ($\bar{C}_{\mathrm{edge}}$)
		& 45.0 FLOPS/node \\
		\rev{Baseline service rate ($k_0$)}
		& \rev{0.1 s$^{-1}$} \\
		\midrule
		\multicolumn{2}{@{}l}{\textbf{Workload (Digital Tide) \& Kinematics}} \\
		\rev{Synthetic workload density (background / peak)}
		& \rev{15.0 / 100.0 FLOP/m$^2$} \\
		\bottomrule
		
	\end{tabularx}
	\vspace*{-5mm}
	\parbox{\columnwidth}{\scriptsize
		\raggedright
		\vspace*{1mm}
		
		Note: \rev{These are illustrative, non-calibrated system and workload parameters. The Milan activity-proxy, independent queue-risk, and graph-level experiments use separately specified configurations.}
		
	}

\end{table}

\subsection{\rev{Kinematic Comparison of Transport Fields}}
\label{sec:sim_kinematic}

\rev{We examine the reconstructed transport field under a prescribed dual-hotspot workload distribution. The experiment uses a manufactured steady local-replacement scenario with $\partial_t\lambda=0$ and $A=S=k\lambda$, so that the effective source reduces to $G_{\mathrm{eff}}=\nabla\cdot(D\nabla\lambda)$. This setting isolates the transport-field reconstruction under the RAD balance rather than the dynamic response to changes in computation service. We compare the RAD-constrained minimum-action field with five adapted reference schemes under the same workload distribution and computing-node configuration: nearest neighbor (NN) \cite{KarpKung2000GPSR}, density gradient (DG) \cite{Intanagonwiwat2000DirectedDiffusion}, capacity-aware greedy (CAG) \cite{Ephremides1980}, an unweighted elliptic-PDE proxy (MCF) \cite{Luo2024PMPF}, and a gradient-delay proxy (F-BPR) \cite{Mahfujul2024AugmentedBP}.}

\begin{figure*}[t]
	\vspace*{-1mm}
	\centering
	\includegraphics[width=1.6\columnwidth]{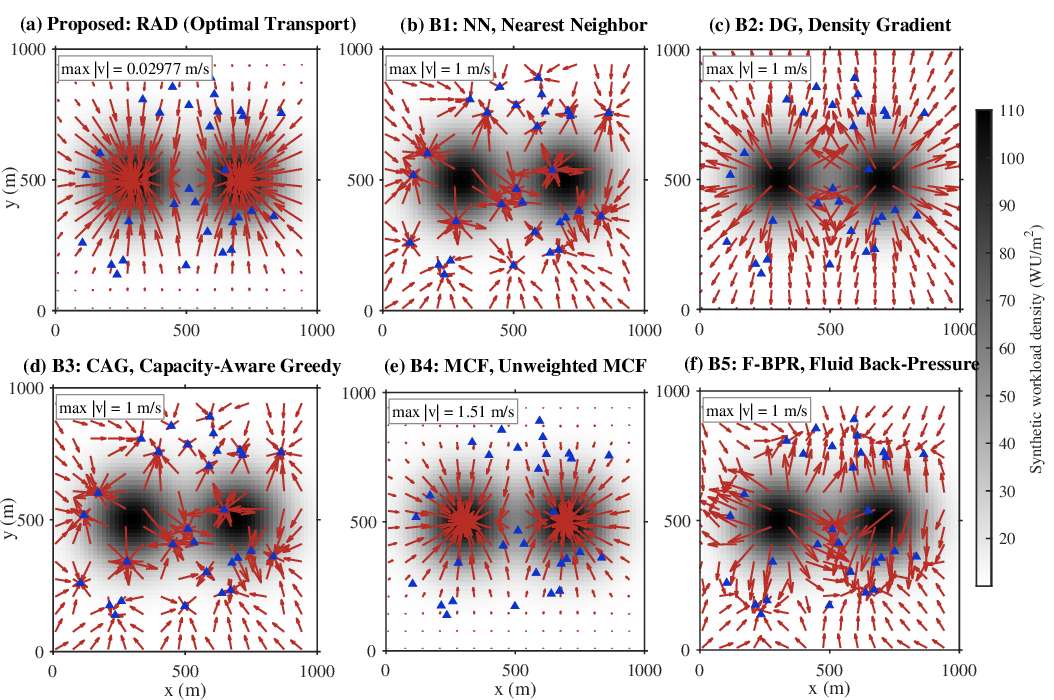}
	\vspace*{-4.5mm}
\caption{\rev{Macroscopic transport-velocity fields under the prescribed dual-hotspot workload snapshot: (a) RAD-constrained minimum-action reconstruction; (b) nearest neighbor (NN); (c) density gradient (DG); (d) capacity-aware greedy (CAG); (e) unweighted macroscopic min-cost flow (MCF); and (f) fluid back-pressure routing (F-BPR). Arrow directions indicate transport, while arrow lengths are nonlinearly enhanced within each panel for visualization. The maximum physical speed is reported separately in each panel.}}
	\label{fig:flow_fields}
	\vspace*{-3mm}
\end{figure*}

\rev{Figure~\ref{fig:flow_fields} illustrates the resulting macroscopic transport fields. RAD produces a smooth potential-driven flow, while NN and CAG exhibit localized directional variations associated with their node-selection rules. DG and F-BPR produce different directional patterns, whereas the MCF proxy exhibits a flow structure close to RAD. For visualization, arrow lengths are nonlinearly enhanced within each panel, with the original maximum speeds reported separately. The displayed arrow lengths therefore do not provide a common physical-speed scale across methods.}

\begin{figure*}[t]
	\vspace*{-1mm}
	\centering
	\includegraphics[width=0.9\textwidth]{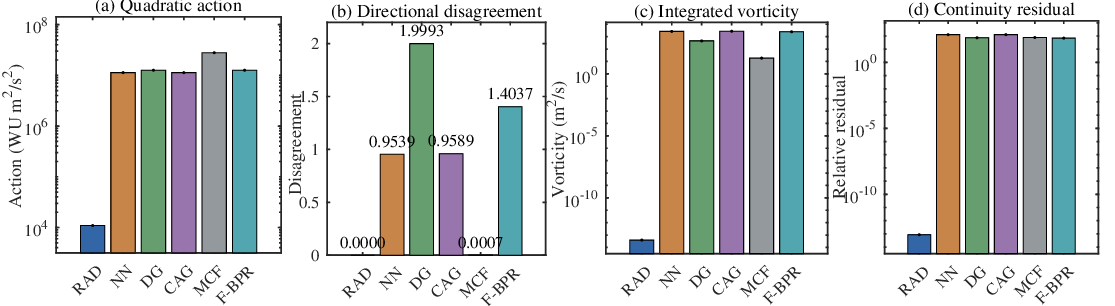}
	\vspace*{-4mm}
\caption{\rev{Quantitative kinematic diagnostics for the RAD reconstruction and five adapted reference fields under the prescribed dual-hotspot workload snapshot. The panels show (a) density-weighted shared-face quadratic transport action $\mathcal E$; (b) demand-weighted directional disagreement relative to RAD; (c) integrated vorticity (unthresholded); and (d) relative $L_2$ continuity-constraint residual. Directional disagreement is weighted by the cell workload mass $\lambda_i A_i$ and evaluated over the common set of cells with nonzero velocity in all six fields. The reference fields are not constrained by the same closed-domain RAD balance and zero-normal-flux boundary condition.}}
	\label{fig:metrics}
	\vspace*{-5mm}
\end{figure*}

\rev{Figure~\ref{fig:metrics} provides four complementary diagnostics: shared-face quadratic transport action, demand-weighted directional disagreement relative to RAD, integrated vorticity, and continuity-constraint residual. Directional disagreement is calculated as the workload-mass-weighted average of $1-\cos\theta_i$, where $\theta_i$ is the angle between the evaluated velocity and RAD velocity at cell $i$. The MCF proxy has a directional disagreement of 0.0007, indicating close alignment with RAD, whereas DG reaches 1.9993, indicating nearly opposite directions under the prescribed field definitions. Nevertheless, directional agreement does not imply satisfaction of the governing workload balance. In particular, MCF exhibits a substantially larger continuity residual despite its close directional alignment with RAD.}

\rev{The RAD reconstruction exhibits near-zero integrated vorticity and satisfies the prescribed continuity and zero-normal-flux constraints to numerical precision. The reference fields are included for kinematic comparison and exhibit different continuity residuals under these constraints. Their quadratic action values are therefore descriptive, while the minimum-action guarantee applies to admissible fields satisfying the same RAD balance and boundary conditions. These results support the numerical consistency of the constrained transport reconstruction and highlight structural differences among the compared fields.}

\subsection{\rev{Exploratory Comparison with Queue-Based Indicators}}

\rev{We compare the compression score $-\mathcal{D}_{\mathrm{CPN}}$ and the complete material-growth score with conventional queue-based indicators under synthetic task arrivals generated independently of the RAD-derived transport field. The evaluation uses disjoint training, validation, and testing trajectories, with alert thresholds fixed on the validation set. The held-out test includes 120 trajectories across burst, periodic, and moving-load scenarios. Each indicator is evaluated using only information available at the assessment time. The target is whether queue occupancy reaches 90\% of buffer capacity within the next three seconds, excluding states already at or above this threshold.}

\rev{The held-out AUROCs are 0.4604 for the compression score $-\mathcal{D}_{\mathrm{CPN}}$, 0.7803 for the complete material-growth score, 0.9489 for current queue length, 0.8045 for backward queue growth, and 0.9533 for arrival--service imbalance. The complete material-growth score detects 31.47\% of evaluable onset events, compared with 52.18\% for current queue length, while producing more false alerts. These results clarify the complementary roles of the two indicator families: direct queue occupancy and local arrival--service imbalance are better suited to short-horizon single-node overflow prediction, whereas the RAD material-balance score provides a macroscopic decomposition of spatial transport, diffusion, and service contributions. The complete synthetic evaluation protocol and scope are provided in Supplementary Section~S6.}

\subsection{\rev{Activity-Proxy-Driven Framework Evaluation}}
\label{sec:activity_proxy_validation}

\rev{To examine the framework under externally observed spatiotemporal activity variation, we use the publicly released Telecom Italia Milan telecommunications dataset \cite{MilanData}. The dataset provides spatially aggregated communication activity at native 10-minute intervals. The reported Internet-activity component is used as an exogenous proxy to construct synthetic task-arrival inputs. Incomplete observations are retained as unknown rather than replaced by zero.}

\subsubsection{\rev{Activity Proxy and Synthetic Arrival Model}}

\rev{The simulation uses the fixed 98-block spatial subdomain selected according to the pre-specified data-availability rule. Let $I^{\mathrm{obs}}_{i,k}$ denote the reported activity proxy for spatial block $i$ and time bucket $k$. The proxy is mapped to a synthetic task-arrival intensity through}
\begin{equation}
	\rev{\gamma_{i,k}=\beta I^{\mathrm{obs}}_{i,k},}
	\label{eq:milan_proxy_arrival}
\end{equation}
\rev{where $\beta\approx7.82\times10^{-4}$ is fixed according to the baseline synthetic-load calibration and shared by all compared methods and the held-out date, rather than fitted to measured MEC task arrivals. The resulting $\gamma_{i,k}$ is a piecewise-constant synthetic task-arrival intensity, expressed in tasks per model second. Each synthetic task carries one work unit (WU). The full calibration and arrival-generation protocol are provided in Supplementary Section~S2.}

\rev{The native $100\times100$ activity grid is aggregated into a $10\times10$ simulation grid by summing each group of $10\times10$ native cells. The fixed data-availability rule retains 98 blocks; the remaining two blocks are excluded without imputation or redistribution. At each model time step, synthetic task arrivals are generated according to}
\begin{equation}
	\rev{N_{i,k,n}\sim\operatorname{Poisson}(\gamma_{i,k}\Delta t),
		\qquad \Delta t=0.1\,\mathrm{s},}
	\label{eq:milan_poisson_arrivals}
\end{equation}
\rev{where $n$ indexes the model time steps within activity bucket $k$. The WU is a simulation-specific workload unit and is not calibrated to physical FLOPs. Accordingly, the reconstructed workload density is expressed in $\mathrm{WU}\,\mathrm{m}^{-2}$, and its time derivative and associated source and sink rates are expressed in $\mathrm{WU}\,\mathrm{m}^{-2}\mathrm{s}^{-1}$.}

\subsubsection{\rev{Held-Out Independent-Bucket Comparison}}

\rev{We first evaluate five methods using the same synthetic requests and server resources. Table~\ref{tab:milan_proxy_results} reports their task-level outcomes on the held-out date of November 3, 2013. The implementation rules of the five policies are detailed in Supplementary Section~S2.}

\begin{table*}[t]
	\centering
	\caption{\rev{Finite-resource simulation results driven by the held-out Milan activity proxy on November 3, 2013.}}
	\vspace*{-3mm}
	\label{tab:milan_proxy_results}
	\scriptsize
	\renewcommand{\arraystretch}{1.12}
	\setlength{\tabcolsep}{5pt}
	\begin{tabular}{lrrrrrr}
		\toprule
		\rev{Method} & \rev{Completed} & \rev{Internal drops} & \rev{External rejections} & \rev{Pending} & \rev{Mean latency (model-s)} & \rev{Throughput (tasks/model-s)} \\
		\midrule
		\rev{Backpressure} & \rev{1,012,938} & \rev{36} & \rev{13} & \rev{19,582} & \rev{1.0379} & \rev{351.715} \\
		\rev{JSQ} & \rev{330,846} & \rev{694,967} & \rev{6,756} & \rev{0} & \rev{0.3780} & \rev{114.877} \\
		\rev{Nearest} & \rev{855,560} & \rev{177,009} & \rev{0} & \rev{0} & \rev{0.2317} & \rev{297.069} \\
		\rev{Operational} & \rev{855,493} & \rev{177,076} & \rev{0} & \rev{0} & \rev{0.1776} & \rev{297.046} \\
		\rev{RAD-guided} & \rev{926,523} & \rev{106,046} & \rev{0} & \rev{0} & \rev{0.2384} & \rev{321.709} \\
		\bottomrule
	\end{tabular}
	\vspace{1mm}
	
	\parbox{0.96\textwidth}{\footnotesize
	\rev{All methods receive the same 1,032,569 synthetic requests. Each native activity bucket is evaluated in an independent 20-model-second episode. Internal drops refer to previously admitted tasks discarded during execution, while external rejections occur before admission. Mean latency is conditional on completion, and pending tasks are not counted as drops.  }}
	\vspace*{-5mm}
\end{table*}

\rev{Table~\ref{tab:milan_proxy_results} highlights distinct execution trade-offs across the five policies under identical finite-resource constraints. RAD-guided forwarding completes 926,523 tasks with no pending backlog, achieving 8.3\% more completions and 40.1\% fewer internal drops than both Nearest and Operational at a completion latency comparable to Nearest (0.2384 versus 0.2317 model seconds). Compared with Backpressure, RAD-guided forwarding has a conditional mean completion latency of 0.2384 model seconds, compared with 1.0379 model seconds for Backpressure, and terminates with no pending tasks. It nevertheless incurs 106,046 internal drops, whereas Backpressure completes 1,012,938 tasks but leaves 19,582 pending. These results show different trade-offs among task completion, internal drops, latency, and pending backlog, rather than universal superiority of RAD-guided forwarding.}

\subsubsection{\rev{Continuous Six-Bucket Evaluation}}
\rev{To examine state persistence, we run two continuous simulations using six consecutive activity buckets from November 2, 2013. The lower-activity window covers 00:00--01:00, whereas the higher-activity window covers 18:00--19:00 and is the highest-activity eligible six-bucket window on that date. Both use the same 98-block domain, proxy-to-arrival mapping, and finite-resource configuration. The aggregate reported activity in the higher-activity window is 1.484 times that in the lower-activity window. The six activity buckets form a 96-model-second input phase, followed by a single 4-second drain phase, giving a total simulation horizon of 100 model seconds. This is a simulation-time mapping, not a real-time replay.}

\rev{For these finite-buffer simulations, the reconstruction source accounts separately for admitted arrivals, executed workload, and internally dropped workload; external rejections are excluded from admitted arrivals. This loss-aware execution balance differs from the analytical service closure $S=k\lambda$ in Section II. The shared-face finite-volume operator imposes zero-normal-flux boundary conditions, and Neumann compatibility is checked on the submitted conservative source without mean correction. Incompatible snapshots are rejected, while compatible systems are solved by sparse LU factorization with a zero-mean gauge. Workload, task, server, and queue states persist across all five bucket transitions. The source construction is detailed in Supplementary Section~S2.}

\rev{The lower-activity run admits 37,314 synthetic tasks, completes 35,684, and drops 1,630 (4.37\%), whereas the higher-activity run admits 55,301, completes 47,148, and drops 8,153 (14.74\%), with no pending tasks at termination in either run. Because the two windows differ in both aggregate volume and spatial distribution, these continuous traces illustrate how distinct external activity profiles drive workload evolution and buffer-loss outcomes while preserving aggregate queue and server states across consecutive intervals.}

\rev{The reconstructed continuum flow is a macroscopic transport representation and is not expected to reproduce individual hop-level execution exactly. The field-to-execution discrepancies are therefore treated as consistency diagnostics.}

\subsubsection{\rev{Snapshot-Level Diffusion Sensitivity}}

\rev{We examine the sensitivity of the reconstructed field to the diffusion coefficient by setting $D_\alpha=\alpha D_0$, with $D_0=3.0\,\mathrm{m}^2/\mathrm{s}$ and $\alpha\in\{0.5,1,2\}$, while keeping the workload snapshots and non-diffusive source fixed. Across 963 valid snapshots, the median relative changes in $\Phi$ and $\mathbf{v}$ are 0.0011\% and 0.0019\% for $\alpha=0.5$, and 0.0022\% and 0.0038\% for $\alpha=2$, respectively. These small aggregate changes are dominated by the 960 input-phase snapshots. In contrast, the three draining-phase snapshots exhibit a different response: the non-diffusive source contribution is negligible, so the effective source is approximately proportional to $\alpha$. The reconstructed potential and velocity therefore scale approximately with $\alpha$, and the quadratic action increases by 300\% at $\alpha=2$. Thus, sensitivity to $D$ is phase-dependent rather than uniformly small. The full distributions and additional action results are provided in Supplementary Section~S3.}

\rev{Figure~\ref{fig:milan_activity_validation} summarizes the two activity inputs, their window-averaged simulated workload-density fields, the continuous evolution of remaining work, and the corresponding finite-resource task outcomes.}

\begin{figure}[t]
	\centering
	\includegraphics[width=0.5\textwidth]{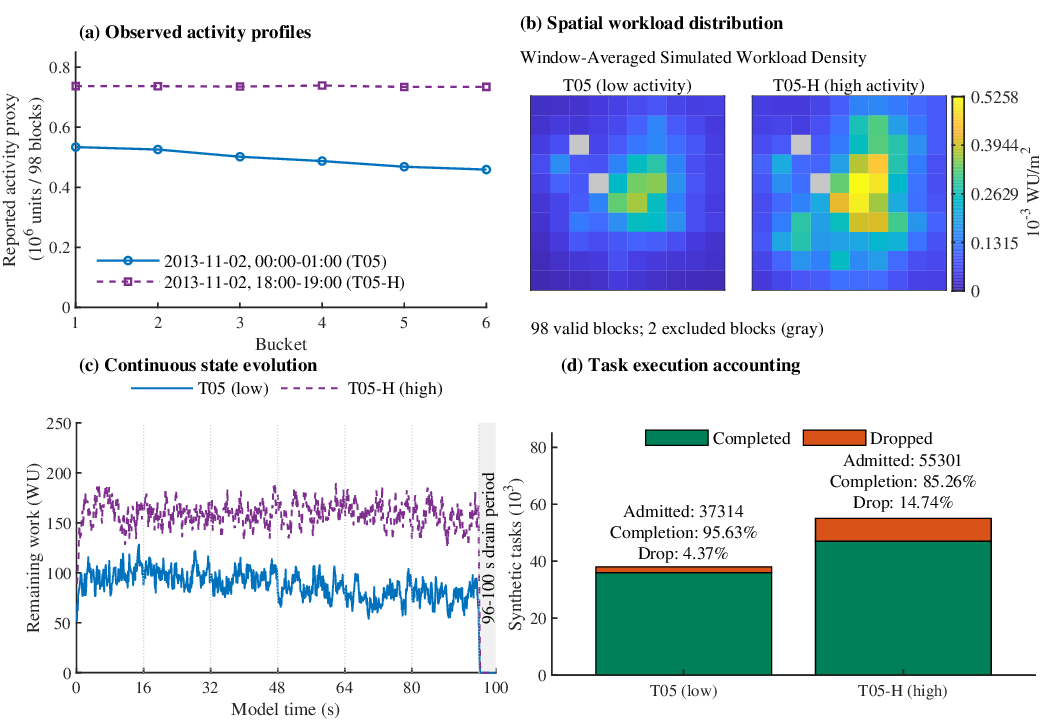}
	\vspace*{-9mm}
	\caption{\rev{Milan activity-proxy-driven framework evaluation. (a) Reported Internet-activity proxy over six consecutive native 10-minute buckets in the lower- and higher-activity windows. (b) Window-averaged synthetic workload density over the 98 valid spatial blocks, with the two excluded blocks shown in gray. (c) Evolution of remaining synthetic work over the 100-model-second simulation horizon, consisting of a 96-second activity-input phase and a 4-second drain phase. (d) Completed and buffer-dropped synthetic tasks; both runs terminate without pending tasks.}}
	\label{fig:milan_activity_validation}
	\vspace*{-5mm}
\end{figure}

\begin{table}[t]
	\vspace*{-1mm}
	\centering
	\caption{\rev{Computational scalability of grid-based potential reconstruction and discrete-node mapping.}}
	\label{tab:runtime_scalability}
	\scriptsize
	\vspace*{-3mm}
	\renewcommand{\arraystretch}{1.12}
	\setlength{\tabcolsep}{2.5pt}
	
	\textbf{\rev{(a) Grid-based AMG-PCG benchmark}}
	\par\vspace{1mm}
	\begin{tabular*}{\columnwidth}{@{\extracolsep{\fill}}lrrrrr@{}}
		\toprule
		\rev{Grid} & \rev{Cells} & \rev{Iterations} &
		\rev{\shortstack{PCG (ms)\\Median}} &
		\rev{\shortstack{Total (ms)\\Median/P90}} &
		\rev{\shortstack{RSS (MiB)\\P90}}\\
		\midrule
		\rev{$64^2$} & \rev{4,096} & \rev{8} &
		\rev{2.83} & \rev{9.16/9.68} & \rev{102.1}\\
		\rev{$128^2$} & \rev{16,384} & \rev{8} &
		\rev{8.49} & \rev{24.83/25.36} & \rev{108.5}\\
		\rev{$256^2$} & \rev{65,536} & \rev{10} &
		\rev{42.81} & \rev{109.10/120.84} & \rev{150.5}\\
		\rev{$512^2$} & \rev{262,144} & \rev{11} &
		\rev{226.13} & \rev{665.33/669.54} & \rev{303.0}\\
		\bottomrule
	\end{tabular*}
	
	\vspace{1mm}
	
	\textbf{\rev{(b) Discrete-node mapping}}
	\par\vspace{1mm}
	\begin{tabular*}{\columnwidth}{@{\extracolsep{\fill}}rrrr@{}}
		\toprule
		\rev{Nodes} &
		\rev{\shortstack{Mapping\\P90 (ms)}} &
		\rev{\shortstack{Output\\P90 (ms)}} &
		\rev{\shortstack{Payload\\(MiB)}}\\
		\midrule
		\rev{25}  & \rev{0.0225} & \rev{0.00108} & \rev{0.0155}\\
		\rev{50}  & \rev{0.0281} & \rev{0.00096} & \rev{0.0607}\\
		\rev{100} & \rev{0.0490} & \rev{0.00140} & \rev{0.2407}\\
		\rev{200} & \rev{0.2301} & \rev{0.00600} & \rev{0.9583}\\
		\rev{400} & \rev{0.9510} & \rev{0.18588} & \rev{3.8239}\\
		\bottomrule
	\end{tabular*}

	\noindent
	\begin{minipage}{\columnwidth}
		\footnotesize
		\rev{For (a), PCG solution times are medians over five measured runs, and total processing times (median/P90) include matrix assembly, AMG setup, PCG solve, and field reconstruction; RSS denotes the P90 of sampled peak resident memory. For (b), mapping and in-memory output times are empirical P90 quantiles over five runs. Additional measurement details are provided in Supplementary Section~S4.}
	\end{minipage}
	
	\vspace{-5mm}
\end{table}

\subsection{\rev{Computational Cost and Scalability}}\label{sec:computational_scalability}

\rev{To evaluate the computational scalability of the potential-field reconstruction, we benchmark AMG-preconditioned conjugate gradients (AMG-PCG) on a manufactured Neumann problem using the shared-face finite-volume discretization, distinct from learning-based PDE solvers \cite{Ding2026MHTransolver}. The benchmark considers four grid resolutions, ranging from $64^2$ to $512^2$, over a fixed $1000\,\mathrm{m}\times1000\,\mathrm{m}$ domain with zero-normal-flux boundary conditions. The AMG hierarchy is rebuilt at each update, and PCG uses a relative tolerance of $10^{-6}$. Each configuration includes one warm-up run and five measured runs. The activity-proxy-driven simulations presented earlier use sparse LU factorization instead of AMG-PCG; the present benchmark separately examines the scalability of iterative potential reconstruction.}

\rev{For regular grids with bounded cell connectivity, the number of shared faces and matrix nonzeros grows linearly with the cell count $N_g$, yielding $O(N_g)$ complexity for matrix assembly and each sparse matrix-vector multiplication. Including AMG hierarchy setup and application, AMG-PCG converges in 8 to 11 iterations across the four tested resolutions. As reported in Table~\ref{tab:runtime_scalability}, the P90 total processing time rises from 9.68 ms at $64^2$ to 669.54 ms at $512^2$, remaining within the 0.1-s model step for the $64^2$ and $128^2$ grids and exceeding it at finer resolutions.}

\rev{For discrete-node mapping on a fixed $128^2$ potential field, the P90 runtime increases from 0.0225 ms at 25 nodes to 0.9510 ms at 400 nodes. Because the prototype builds dense pairwise potential-difference and forwarding-weight matrices, mapping incurs $O(N_s^2)$ computational and storage costs in the node count $N_s$, with topology construction timed separately and output timing reflecting in-memory array copying.}

\rev{All timings isolate single-workstation numerical assembly, solving, and in-memory mapping, excluding distributed telemetry collection, synchronization, and control-plane transmission overhead. Detailed solver settings, residual checks, and memory sampling are provided in Supplementary Section~S4.}

\vspace*{-2mm}
\section{Conclusion}\label{S7}
 
\rev{This paper developed a non-conservative reaction-advection-diffusion (RAD) framework to describe the spatial evolution of unfinished computational work in computing power networks. Because workload balance determines only the divergence of the task flux, we introduced a density-weighted minimum-action principle to reconstruct the transport field through a weighted Poisson equation under explicit solvability and boundary conditions. The reconstructed field provides the task-compute flux and a material-growth identity that relates advective compression to diffusion, task arrivals, and local computation. We also derived an energy-efficiency-maximizing infrastructure density under a specified throughput and power model, with inverse-square-root scaling obtained as a special case of quadratic coordination overhead.}

\rev{Numerical evaluations compared the reconstructed field with alternative transport constructions and examined its consistency with the prescribed boundary conditions. Milan Internet-activity observations were used as exogenous proxies for synthetic task arrivals to evaluate workload evolution and finite-capacity execution, including internal losses. Additional experiments examined diffusion sensitivity, potential-solver scalability, and coordination-overhead scaling under different graph architectures. An independent synthetic queue-risk comparison showed stronger short-horizon predictive discrimination from conventional queue-based indicators than from the field-derived scores. Future work will focus on calibration with operational MEC workloads and distributed real-time potential reconstruction.}

\small

\newpage
	\begin{center}
	{\Large\bfseries Supplementary Material}\\[5pt]
	{\large\bfseries Thermodynamics of Computing Power Networks: A Reaction-Advection-Diffusion Framework}
\end{center}

\vspace{4pt}
This supplementary material provides the detailed mathematical proofs, implementation protocols, snapshot-level audit information, and additional numerical results referred to in the main manuscript.  


\section{  Detailed Mathematical Proofs}
\label{supp:proofs}

\vspace*{-2mm}
\subsection{Proof of Lemma 1}
\label{supp:proof_hodge}

Fix a non-idle snapshot and suppress the time argument. By Assumption~1, the density is bounded above and bounded away from zero. Hence, the weighted norm induced by
\begin{equation}
	\langle\mathbf{u},\mathbf{w}\rangle_{\lambda}
	=
	\int_{\Omega}\lambda(\mathbf{x})\,
	\mathbf{u}(\mathbf{x})\cdot\mathbf{w}(\mathbf{x})\,
	\mathrm{d}\mathbf{x}
	\label{eq:supp_weighted_inner}
\end{equation}
is equivalent to the standard $L^2(\Omega)$ norm.

Consider the quotient space $V=H^1(\Omega)/\mathbb{R}$ and define
\begin{equation}
	a(\Phi,\Psi)
	=
	\int_{\Omega}\lambda\nabla\Phi\cdot\nabla\Psi\,
	\mathrm{d}\mathbf{x},
	\qquad
	\ell(\Psi)
	=
	-\int_{\Omega}\lambda\mathbf{v}\cdot\nabla\Psi\,
	\mathrm{d}\mathbf{x}.
	\label{eq:supp_hodge_weak_forms}
\end{equation}
The upper bound on $\lambda$ makes $a(\cdot,\cdot)$ bounded on $V$. Its positive lower bound, together with the Poincar\'e inequality on the quotient space, makes $a$ coercive. Moreover, $\ell$ is a bounded linear functional because $\lambda$ is bounded and $\mathbf{v}\in[L^2_{\lambda}(\Omega)]^d$. It is well-defined on the quotient space since it depends only on $\nabla\Psi$.

The Lax--Milgram theorem therefore gives a unique $\Phi\in V$ satisfying
\begin{equation}
	\int_{\Omega}\lambda\nabla\Phi\cdot\nabla\Psi\,
	\mathrm{d}\mathbf{x}
	=
	-\int_{\Omega}\lambda\mathbf{v}\cdot\nabla\Psi\,
	\mathrm{d}\mathbf{x},
	\qquad \forall\,\Psi\in H^1(\Omega).
	\label{eq:supp_hodge_weak}
\end{equation}
This is the weak formulation of
\[
\nabla\cdot(\lambda\nabla\Phi)
=
-\nabla\cdot(\lambda\mathbf{v}),
\qquad
\lambda\nabla\Phi\cdot\mathbf{n}=0
\quad\text{on }\partial\Omega.
\]
The homogeneous weighted Neumann condition is the natural boundary condition of the weak problem.

Now define
$
\mathbf{v}_{\mathrm{rot}}=\mathbf{v}+\nabla\Phi.
$
Equation~\eqref{eq:supp_hodge_weak} gives
\[
\int_{\Omega}\lambda\mathbf{v}_{\mathrm{rot}}\cdot\nabla\Psi\,
\mathrm{d}\mathbf{x}=0,
\qquad \forall\,\Psi\in H^1(\Omega).
\]
Thus, $\nabla\cdot(\lambda\mathbf{v}_{\mathrm{rot}})=0$ in the weak sense. Since both $\lambda\mathbf{v}$ and $\lambda\nabla\Phi$ have zero normal trace, $\lambda\mathbf{v}_{\mathrm{rot}}\cdot\mathbf{n}=0$ on $\partial\Omega$.

Taking $\Psi=\Phi$ in the preceding weak identity yields
\[
\int_{\Omega}\lambda\nabla\Phi\cdot
\mathbf{v}_{\mathrm{rot}}\,\mathrm{d}\mathbf{x}=0.
\]
Finally, substituting
$\mathbf{v}=-\nabla\Phi+\mathbf{v}_{\mathrm{rot}}$
into the weighted quadratic functional and using this orthogonality gives
\[
\int_{\Omega}\lambda\|\mathbf{v}\|^2\,\mathrm{d}\mathbf{x}
=
\int_{\Omega}\lambda\|\nabla\Phi\|^2\,\mathrm{d}\mathbf{x}
+
\int_{\Omega}\lambda\|\mathbf{v}_{\mathrm{rot}}\|^2\,\mathrm{d}\mathbf{x},
\]
which is the decomposition stated in Lemma~1.
\hfill$\square$

\vspace*{-2mm}
\subsection{Proof of Theorem 1}
\label{supp:proof_compatibility}

Let
\[
G_{\mathrm{eff}}
=
\nabla\cdot(D\nabla\lambda)-S+A-\partial_t\lambda,
\]
as defined in the main manuscript. The weighted Neumann problem
\[
\nabla\cdot(\lambda\nabla\Phi)=-G_{\mathrm{eff}},
\qquad
\lambda\nabla\Phi\cdot\mathbf{n}=0
\quad\text{on }\partial\Omega
\]
has the weak formulation
\begin{equation}
	\int_{\Omega}\lambda\nabla\Phi\cdot\nabla\Psi\,
	\mathrm{d}\mathbf{x}
	=
	\int_{\Omega}G_{\mathrm{eff}}\Psi\,
	\mathrm{d}\mathbf{x},
	\qquad \forall\,\Psi\in H^1(\Omega).
	\label{eq:supp_neumann_weak}
\end{equation}
Under Assumption~1, the bilinear form on the left is bounded and coercive on $H^1(\Omega)/\mathbb{R}$. Assumption~2 ensures $G_{\mathrm{eff}}\in L^2(\Omega)$, so the right-hand side defines a bounded functional on $H^1(\Omega)$. It descends to the quotient space precisely when it annihilates constants, namely,
\begin{equation}
	\int_{\Omega}G_{\mathrm{eff}}(\mathbf{x},t)\,
	\mathrm{d}\mathbf{x}=0.
	\label{eq:supp_fredholm_condition}
\end{equation}
Consequently, the Lax--Milgram theorem gives a weak solution unique up to an additive constant when \eqref{eq:supp_fredholm_condition} holds. Conversely, testing \eqref{eq:supp_neumann_weak} with a constant function shows that this compatibility condition is necessary.

It remains to express \eqref{eq:supp_fredholm_condition} in terms of the macroscopic workload balance. Substituting the definition of $G_{\mathrm{eff}}$ gives
\[
\int_{\Omega}
\left[
\nabla\cdot(D\nabla\lambda)-S+A-\partial_t\lambda
\right]\mathrm{d}\mathbf{x}=0.
\]
By the divergence theorem and Assumption~2,
\[
\int_{\Omega}\nabla\cdot(D\nabla\lambda)\,
\mathrm{d}\mathbf{x}
=
\int_{\partial\Omega}D\nabla\lambda\cdot\mathbf{n}\,
\mathrm{d}\sigma=0.
\]
Differentiating the spatial integral of $\lambda$ with respect to time and rearranging the remaining terms therefore yields
\[
\frac{\mathrm{d}}{\mathrm{d}t}
\int_{\Omega}\lambda(\mathbf{x},t)\,\mathrm{d}\mathbf{x}
=
\int_{\Omega}A(\mathbf{x},t)\,\mathrm{d}\mathbf{x}
-
\int_{\Omega}S(\mathbf{x},t)\,\mathrm{d}\mathbf{x},
\]
which is precisely the compatibility condition in Theorem~1. This proves both necessity and sufficiency.
\hfill$\square$

\section{Milan Activity-Driven Workload Evaluation}
\label{supp:milan}
Section~VI-D of the main manuscript uses the Telecom Italia Milan data to examine the framework under
observed spatial and temporal variations in communication activity. Because the dataset does not record computing-task arrivals, the reported activity is used only to construct synthetic workload inputs. This section explains that conversion and describes two complementary evaluations: an independent-bucket comparison of five routing policies and continuous simulations that preserve system state across six consecutive activity buckets.

\vspace*{-2mm}
\subsection{From observed activity to synthetic task arrivals}

The Telecom Italia Milan dataset reports spatially aggregated communication activity every 10 minutes. We use its Internet-activity component as an external input for constructing spatially varying synthetic task arrivals. This activity is a demand proxy: it does not measure computing-task arrivals or actual MEC workload. Missing observations are kept as missing values rather than being interpreted as zero activity.

We first convert the native $100\times100$ grid into a coarser $10\times10$ block grid by summing each nonoverlapping group of $10\times10$ cells. A fixed spatial domain is then selected using the 144 ten-minute intervals on November 1, 2013. A block is retained only when all of its native cells have reported Internet-activity values in every interval. We keep the largest four-neighbor connected component of these blocks, which contains 98 blocks. This mask is then used unchanged on the evaluation dates. In this way, the spatial domain remains the same across experiments, and missing values are neither imputed nor redistributed.

Let $I^{\mathrm{obs}}_{i,k}$ denote the aggregated reported Internet-activity proxy for retained block $i$ and native time bucket $k$. The proxy is mapped to a synthetic task-arrival intensity according to
\begin{equation}
	\gamma_{i,k}=\beta I^{\mathrm{obs}}_{i,k}.
	\label{eq:supp_milan_proxy}
\end{equation}

The coefficient $\beta$ sets the scale of the synthetic workload. We determine it once from the prescribed reference load:
\begin{equation}
	\beta=
	\frac{\Lambda_{\mathrm{ref}}}
	{N_{\mathrm{native}}\overline I_{\mathrm{cal}}}
	\approx 7.82131\times10^{-4},
	\label{eq:supp_milan_beta}
\end{equation}
Here, $N_{\mathrm{native}}=10^4$ is the number of cells in the original grid, $\overline I_{\mathrm{cal}}\approx57.2794$ is the mean of the available native-cell activity values over the 144 intervals on November 1, 2013, and $\Lambda_{\mathrm{ref}}=448$ tasks per model second is the prescribed aggregate reference intensity from the earlier 64-cell synthetic configuration. Missing observations are excluded when computing $\overline I_{\mathrm{cal}}$, and this mean is calculated before selecting the 98-block domain. Thus, $\beta$ establishes a consistent synthetic workload scale; it is not a physical conversion from communication activity to MEC task arrivals. We keep the same value for every evaluation date and routing policy, including the held-out November 3 test, and do not renormalize individual windows.

For each retained block, $\gamma_{i,k}$ is treated as a constant synthetic arrival intensity during bucket $k$, measured in tasks per model second. The number of tasks generated in one simulation step is sampled as
\begin{equation}
	N_{i,k,n}\sim
	\operatorname{Poisson}(\gamma_{i,k}\Delta t),
	\qquad
	\Delta t=0.1\,\mathrm{s},
	\label{eq:supp_milan_poisson}
\end{equation}
where $n$ indexes the time steps within bucket $k$. Each generated task carries one work unit (WU), defined for this simulation rather than as a measured number of FLOPs. Accordingly, the reconstructed workload density is expressed in $\mathrm{WU}\,\mathrm{m}^{-2}$, and its time derivative and associated source and sink rates are expressed in $\mathrm{WU}\,\mathrm{m}^{-2}\mathrm{s}^{-1}$. The simulator tracks the work that remains unfinished after arrivals, service, and forwarding. This outstanding workload is then mapped to the continuum density over the 98-block domain using a mass-preserving observation operator. The distinction is important: the activity proxy determines the arrival intensity, whereas the density field represents the workload that is actually still in the system.
\subsection{Held-out Five-Policy Comparison}

The first evaluation compares five routing policies using the November 3 activity trace, which is held out from the spatial-domain selection and workload calibration. Each native activity bucket is simulated independently: arrivals are generated for 16 model seconds, followed by a 4-second drain, and all queues start empty at the beginning of each bucket. Every policy receives the same synthetic requests and uses the same infrastructure: 30 servers, nominal service rates of 20 WU/s scaled by factors from 0.8 to 1.2, first-come-first-served (FCFS) service, eight-task buffers for admission, forwarding, and computation, and 10-Mbit/s links. The comparison therefore focuses on differences in routing and waiting decisions under common resource constraints.

The five policies differ in how they select a destination or decide whether to forward a task. RAD-guided uses the latest reconstructed potential to determine a route toward a server; it treats servers as absorbing destinations and uses breadth-first search when the potential-based route is unavailable. Nearest chooses the available server requiring the fewest hops. Join-the-shortest-queue (JSQ) chooses the server with the shortest current computation queue, breaking ties by server ID; it does not reserve capacity for tasks that are already in transit. Operational minimizes the estimated communication time plus $(q+1)/\mu$, where $q$ is the server queue length and $\mu$ is its service rate. Backpressure forwards a task along a link with a positive queue differential and otherwise leaves it waiting.

All five policies are subject to the same finite buffers, server capacities, and link rates. Only their routing and waiting rules differ. The simulator records requests rejected before admission, tasks dropped after admission, and tasks still unfinished as separate outcomes. The corresponding policy comparison is reported in Section~VI of the main manuscript; the details above specify the common test conditions and the implementation of each policy.
\subsection{Continuous six-bucket traces}

The second evaluation asks whether the framework can process successive activity inputs while retaining the workload and queue states created by earlier buckets. We therefore run two simulations, each using six consecutive 10-minute buckets from November 2, 2013. The lower-activity trace covers 00:00--01:00 (zero-based slots 0--5). The higher-activity trace covers 18:00--19:00 (slots 108--113); among the 139 six-bucket windows satisfying the same data-availability rule, this window has the highest reported activity. The window is selected using the activity data alone, before examining simulation outcomes. Both runs use the same 98-block domain, activity definition, calibration coefficient, and finite-resource configuration. The aggregate reported activity in the higher-activity window is 1.484 times that in the lower-activity window.

For the simulation, each 10-minute data bucket is represented by 16 model seconds. The six buckets thus form a 96-second input phase, followed by a 4-second drain phase, giving a 100-model-second run. This mapping compresses the observation intervals for simulation; it is not a real-time replay of Milan traffic. To keep the comparison reproducible, the six Poisson arrival sequences generated for each trace are fixed and reused. Unlike the independent-bucket experiment above, the workload, task, server, and queue states are not reset at the five bucket boundaries.

\vspace*{-2mm}
\subsection{From task records to the continuum field}

To connect the discrete simulator to the continuum model, we map the outstanding task workload at each time step to a spatial density. Let $B$ be the oriented incidence matrix of the internal faces, $V$ the common cell area, and $\mathbf W^n$ the vector of unfinished workload at step $n$, measured in work units. The mapping uses the fixed observation matrix $K$:
\[
K=(I+BB^{\mathsf T})^{-1},\qquad
\boldsymbol{\lambda}^n=\frac{K\mathbf W^n}{V}.
\]
Because the reconstruction graph is connected, every entry of $K$ is positive and each column sums to one. The mapping therefore redistributes the existing workload across the reconstruction cells while preserving its total; it does not add an artificial positive background. If the entire system is idle, the resulting zero-density state is skipped rather than passed to the potential solver.

The workload in the simulator changes through four processes: newly admitted tasks add work, service removes completed work, buffer overflow may drop work, and forwarding moves work between cells. Let $\mathbf a^n$, $\mathbf s^n$, and $\boldsymbol{\ell}^n$ denote the admitted, executed, and internally dropped workload during step $n$, and let $\mathbf f^n$ denote the signed transfers across internal faces. The resulting inventory balance is
\[
\mathbf W^n-\mathbf W^{n-1}
=\mathbf a^n-\mathbf s^n-\boldsymbol{\ell}^n-B\mathbf f^n.
\]
Applying the same spatial mapping to the admitted, completed, and dropped workload gives the corresponding source and sink rates per unit area:
\[
A_h^n=\frac{K\mathbf a^n}{V\Delta t},\qquad
S_{\mathrm{exec},h}^n=\frac{K\mathbf s^n}{V\Delta t},\qquad
L_h^n=\frac{K\boldsymbol{\ell}^n}{V\Delta t}.
\]

The source supplied to the potential reconstruction must account for both diffusion and the observed changes in workload. Let $\mathbf g_{\mathrm{diff}}^n$ be the finite-volume approximation of $\nabla\cdot(D\nabla\lambda)$, formed from shared-face diffusion fluxes with zero normal flux at the boundary. Also define the discrete density change as $\delta_t\boldsymbol{\lambda}^n=(\boldsymbol{\lambda}^n-\boldsymbol{\lambda}^{n-1})/\Delta t$. The resulting loss-aware source is
\[
\mathbf G_{\mathrm{exec}}^n
=\mathbf g_{\mathrm{diff}}^n+A_h^n-S_{\mathrm{exec},h}^n-L_h^n-\delta_t\boldsymbol{\lambda}^n
=\mathbf g_{\mathrm{diff}}^n+\frac{KB\mathbf f^n}{V\Delta t}.
\]
The two expressions for $\mathbf G_{\mathrm{exec}}^n$ are algebraically equivalent: the first is obtained from the workload inventory, while the second uses the measured forwarding fluxes. We submit the flux-based form to the shared-face finite-volume solver and use the inventory-based form as an independent accounting check. Before solving, we test the Neumann compatibility condition on the submitted source. We do not alter an incompatible source by subtracting its mean; such a snapshot is rejected. Compatible systems are solved by sparse LU factorization (\texttt{splu}), and the potential is normalized to have zero volume-weighted mean. Requests rejected before admission are not included in $A_h^n$, whereas workload dropped inside the system is counted in $L_h^n$.

The lower-activity run completes 35,684 tasks and drops 1,630 (4.37\%), whereas the higher-activity run completes 47,148 tasks and drops 8,153 (14.74\%), with no pending tasks at termination in either run. Because the two windows differ in both aggregate volume and spatial distribution, their comparison illustrates system behavior under two distinct external activity profiles while carrying aggregate workload, queue, and server states across consecutive intervals. (In the lower-activity run, no individual task happens to be in transit at the five boundary instants.)

\vspace*{-2mm}
\subsection{Interpretation of Continuum Reconstruction and Discrete Execution}

The continuum field describes workload transport at an aggregate spatial and temporal scale, whereas the simulator records individual task-forwarding events. These quantities are therefore not expected to match edge by edge. Their differences are interpreted as diagnostics of the coupling between the continuum representation and discrete execution, with the distinct aggregation scales kept in mind.

\section{Diffusion-Coefficient Sensitivity of the Reconstruction}
\label{supp:diffusion_sensitivity}
Section~VI-D of the main manuscript examines how the reconstructed field responds to the diffusion coefficient. Here, we give the snapshot-level results behind that comparison. The workload snapshots are held fixed while the diffusion coefficient is varied, so the test isolates the effect of this coefficient on the reconstructed potential, velocity, and quadratic transport action.

We use the saved snapshots from the lower-activity simulation and scale the baseline diffusion coefficient as follows:
\begin{equation}
	D_{\alpha}=\alpha D_0,\quad
	D_0=3.0\,\mathrm{m}^2/\mathrm{s},\quad
	\alpha\in\{0.5,1,2\}.
	\label{eq:supp_diffusion_scaling}
\end{equation}
To separate the effect of diffusion from the other terms in the effective source, let $G_0$ be the source at the baseline $D=D_0$. We write it as the sum of the diffusion contribution and a remaining, non-diffusive part:
\begin{equation}
	R=G_0-\mathrm{diff}_0,\qquad
	\mathrm{diff}_0=\nabla\cdot(D_0\nabla\lambda).
\end{equation}
When only $D$ is changed, the diffusion contribution is multiplied by $\alpha$, while the non-diffusive remainder is kept fixed. The perturbed source is therefore
\begin{equation}
	G_{\alpha}=R+\alpha\mathrm{diff}_0.
	\label{eq:supp_geff_alpha}
\end{equation}

All reconstructions use the same 98-cell, 172-face finite-volume grid, boundary conditions, and sparse LU solver. We also use the same zero-volume-weighted-mean gauge, so that differences in the potential are not caused by a change in its arbitrary additive constant. Relative to the baseline reconstruction at $\alpha=1$, the changes in the potential and velocity are measured by
\begin{align}
	\delta_{\Phi}(\alpha)
	&=\frac{\|\Phi_{\alpha}-\Phi_1\|_V}
	{\max\{\|\Phi_1\|_V,10^{-30}\}},\\
	\delta_{\mathbf v}(\alpha)
	&=\frac{\|\mathbf v_{\alpha}-\mathbf v_1\|_F}
	{\max\{\|\mathbf v_1\|_F,10^{-30}\}},
\end{align}
Here, $\|\Phi\|_V=(\sum_i V_i\Phi_i^2)^{1/2}$ is the volume-weighted norm of the potential, and $\|\cdot\|_F$ is the Frobenius norm of the face-based velocity field. Both ratios are dimensionless; multiplying them by 100 gives percentage changes. The small denominator safeguards are included only to avoid division by zero.

Of the 1,000 recorded states, 963 contain nonzero workload and are submitted to the potential solver. They comprise 960 input-phase snapshots and three draining-phase snapshots. The other 37 states are fully idle and are excluded from the potential comparison. For all 963 solved snapshots, the reconstruction at $\alpha=1$ reproduces the corresponding baseline result.

The changes remain small over the input-phase-dominated set. For $\alpha=0.5$, the median and 95th-percentile changes are 0.0011\% and 0.0019\% for the potential, and 0.0019\% and 0.0032\% for the velocity. For $\alpha=2$, the corresponding values are 0.0022\% and 0.0039\% for the potential, and 0.0038\% and 0.0064\% for the velocity.

The aggregate statistics above are dominated by the 960 input-phase snapshots. The three draining-phase snapshots behave differently: at 96.1--96.3 model seconds, the non-diffusive remainder $R$ is negligible, while the diffusion contribution remains nonzero. The source is then approximately proportional to $\alpha$. Because the elliptic reconstruction uses the same density-weighted operator for each value of $\alpha$, the reconstructed potential and velocity also scale approximately with $\alpha$. The quadratic transport action consequently increases by 300\% when $\alpha$ is doubled. Because this draining-phase behavior is observed over three snapshots, it illustrates the diffusion-dominated regime during queue depletion rather than a broad statistical sample of draining states.

\begin{figure}[t]
	\centering
	\includegraphics[width=\columnwidth]{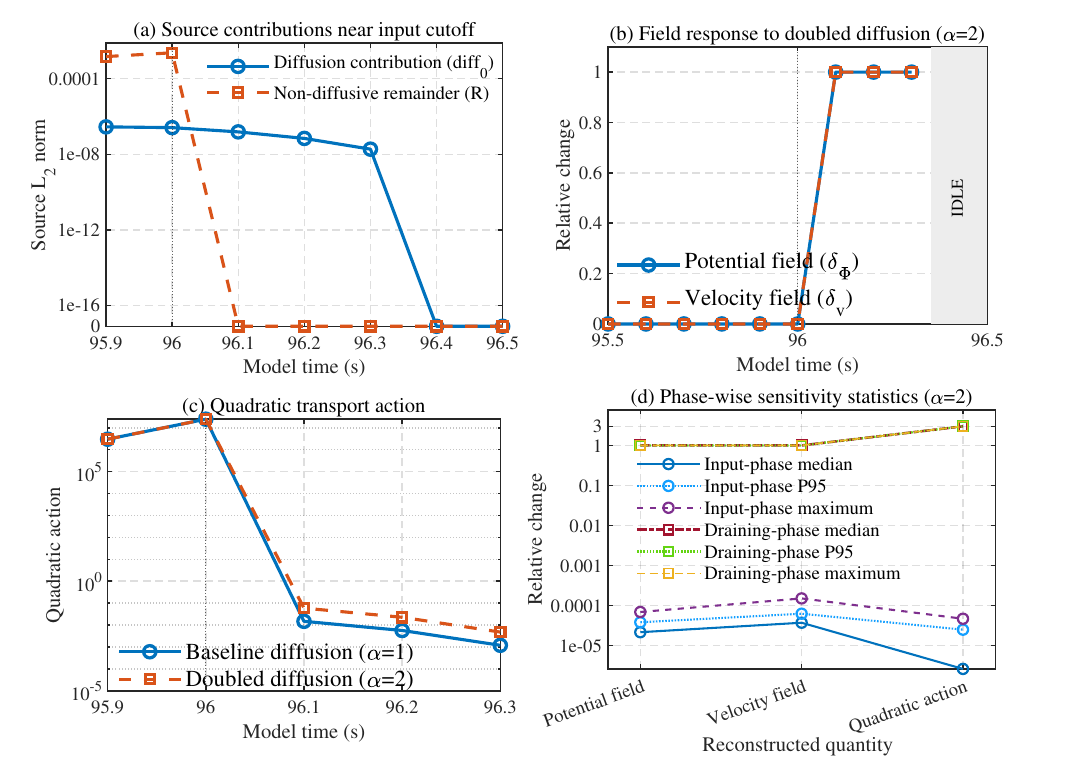}
	\vspace*{-9mm}
	\caption{Diffusion-coefficient sensitivity of the RAD-constrained potential reconstruction. (a) Diffusive and non-diffusive source contributions near the input-phase cutoff; (b) relative changes in the potential and velocity; (c) quadratic transport actions	for $\alpha=1$ and $2$; and (d) phase-wise sensitivity statistics.	The dotted line marks the end of the input phase, and the shaded region indicates the idle period.}
	\label{fig:supp_diffusion_sensitivity}
	\vspace*{-5mm}
\end{figure}

\section{Computational Scalability and Coordination Overhead}
\label{supp:computational}
Section~VI-E of the main manuscript discusses the computational cost of reconstructing the field and mapping it to discrete network nodes. Section~V-C analyzes how coordination overhead depends on network density. This section supplies the measurements behind both discussions. We treat them separately: the first two benchmarks measure local numerical computation, while the graph-level experiment examines topology-dependent coordination costs under a prescribed communication model.

\vspace*{-2mm}
\subsection{Grid-based AMG-PCG benchmark}

The Milan activity-driven simulations use sparse LU factorization on the 98-cell reconstruction domain. To examine how the elliptic solve scales on larger regular grids, we run a separate benchmark using algebraic-multigrid-preconditioned conjugate gradients (AMG-PCG). This benchmark uses a $1000\,\mathrm{m}\times1000\,\mathrm{m}$ domain and the following manufactured fields:
\begin{equation*}
	\begin{aligned}
		\lambda(x,y)
		&=1+0.2\cos\left(\frac{\pi x}{L}\right)
		\cos\left(\frac{\pi y}{L}\right),\\
		\Phi_{\mathrm{ex}}(x,y)
		&=\cos\left(\frac{\pi x}{L}\right)
		\cos\left(\frac{\pi y}{L}\right).
	\end{aligned}
\end{equation*}
where $L=1000\,\mathrm{m}$. We form the discrete source as $\mathbf b=H\boldsymbol{\Phi}_{\mathrm{ex}}$, with $H$ denoting the density-weighted finite-volume matrix under zero-normal-flux boundary conditions. Since the source is generated from the prescribed potential using the same discrete operator, this test checks whether the solver recovers the discrete solution and measures its computational cost. It is not a grid-convergence study against an independently specified continuous source.

We test four grid resolutions, from $64^2$ to $512^2$ cells. For each solve, the AMG hierarchy is rebuilt and used as a V-cycle preconditioner. PCG starts from a zero initial guess, uses a relative tolerance of $10^{-6}$ and zero absolute tolerance, and is capped at 2,000 iterations. Each configuration has one warm-up run followed by five measured runs. All measurements are taken on a six-core workstation with approximately 31\,GiB of RAM; the numerical computations themselves are single-threaded.

The finite-volume matrix remains sparse as the grid is refined. Let $N_g$ be the number of cells and $M_g$ the number of shared-face couplings. Because each cell has a bounded number of neighbors on a regular grid, $M_g=O(N_g)$, and the matrix has $O(N_g)$ nonzero entries. Matrix assembly and each sparse matrix-vector multiplication therefore scale linearly with the grid size. The full solution time also includes AMG setup, the number of PCG iterations, and the cost of applying the preconditioner:
\begin{equation}
	T_{\mathrm{grid}}
	=
	T_{\mathrm{asm}}+T_{\mathrm{AMG,setup}}
	+n_{\mathrm{it}}\bigl(T_{\mathrm{SpMV}}+T_{\mathrm{AMG,apply}}\bigr)
	+T_{\mathrm{rec}}.
	\label{eq:supp_runtime_decomp}
\end{equation}
Across the four tested grid resolutions, AMG-PCG converges in 8--11 iterations.

\begin{table}[t]
	\centering
	\caption{Grid-based AMG-PCG benchmark. Total time is reported as median/P90.}
	\label{tab:supp_grid_runtime}
	\vspace*{-2mm}
	\small
	\setlength{\tabcolsep}{4pt}
	\begin{tabular}{@{}lrrrrr@{}}
		\toprule
		Grid & Cells & Iter. & PCG (ms) & Total (ms) & RSS (MiB)\\
		\midrule
		$64^2$  & 4,096   & 8  & 2.83   & 9.16/9.68     & 102.1\\
		$128^2$ & 16,384  & 8  & 8.49   & 24.83/25.36   & 108.5\\
		$256^2$ & 65,536  & 10 & 42.81  & 109.10/120.84 & 150.5\\
		$512^2$ & 262,144 & 11 & 226.13 & 665.33/669.54 & 303.0\\
		\bottomrule
	\end{tabular}
	\vspace*{-3mm}
\end{table}

The reported total time includes matrix construction, AMG setup, the PCG solve, and reconstruction of the potential and face-based transport quantities. Across the four grids, the P90 of the full relative residual ranges from $1.30\times10^{-7}$ to $1.82\times10^{-7}$, and every tested case passes the prescribed compatibility and residual checks. RSS reports the empirical P90 of peak resident memory sampled every 3 ms over five measured runs, so shorter allocation spikes may not be captured.

Using the $0.1$-s simulation step as a local computation reference, the P90 solver runtime stays within budget on the $64^2$ and $128^2$ grids and exceeds it on the $256^2$ and $512^2$ grids (Table~\ref{tab:supp_grid_runtime}).

\vspace*{-2mm}
\subsection{Discrete-node mapping benchmark}

After the continuum potential has been reconstructed, it must be associated with the discrete network nodes used by the forwarding procedure. We benchmark this mapping using a fixed $128^2$ potential field and network sizes from 25 to 400 nodes. The current implementation forms dense pairwise potential-difference and forwarding-weight matrices. As a result, both its computation and storage grow as $O(N_s^2)$, where $N_s$ is the number of discrete nodes.

\begin{table}[t]
	\scriptsize
	\centering
	\caption{Discrete-node mapping benchmark. Values are P90 over five measured repetitions.}
	\label{tab:supp_mapping_runtime}
	\vspace*{-2mm}
	\small
	\setlength{\tabcolsep}{5pt}
	\begin{tabular}{@{}rrrr@{}}
		\toprule
		Nodes & Mapping (ms) & Output (ms) & Payload (MiB)\\
		\midrule
		25  & 0.0225 & 0.00108 & 0.0155\\
		50  & 0.0281 & 0.00096 & 0.0607\\
		100 & 0.0490 & 0.00140 & 0.2407\\
		200 & 0.2301 & 0.00600 & 0.9583\\
		400 & 0.9510 & 0.18588 & 3.8239\\
		\bottomrule
	\end{tabular}
	\vspace*{-4mm}
\end{table}

The mapping and output times in Table~\ref{tab:supp_mapping_runtime} measure local array operations. In particular, the output time is an in-memory copy, not the transmission of control messages over a network; topology construction is also timed separately. The benchmark therefore measures local solver and mapping costs on one workstation. It does not include distributed state collection, synchronization, message transmission, or command dissemination, and should not be interpreted as an end-to-end orchestration latency.

\vspace*{-2mm}
\subsection{Graph-Level Coordination-Scaling Evaluation}
\label{supp:graph_coordination}

The analytical discussion in Section~V-C relates coordination overhead to infrastructure density. In a network, however, the number and length of coordination links depend on how neighbors are selected. We therefore use a graph-level simulation to compare two directed topologies over a $1\,\mathrm{km}^2$ region: fixed-radius connectivity, with a 350\,m radius, and fixed-outdegree connectivity, with four outgoing neighbors per node. Each topology is tested at six node densities (30, 45, 60, 90, 120, and 180 nodes/km$^2$), using six topology seeds and two offered loads (8 and 24 tasks/(node$\cdot$s)). This gives 144 experimental configurations.

To make the coordination cost explicit, each directed edge sends one 128-byte message every 0.5\,s. There are therefore 40 synchronization rounds during the 20-s experiment. The energy assigned to one message on edge $(i,j)$ is modeled as
\begin{equation}
	e_{ij}
	=
	0.1
	+10^{-5}b_{\mathrm{msg}}
	+10^{-6}d_{ij}^{2}
	\quad \mathrm{J},
	\label{eq:supp_exp3_message_energy}
\end{equation}
where $b_{\mathrm{msg}}=128$ is the message size in bytes and $d_{ij}$ is the edge length in meters. The total coordination energy is
\begin{equation}
	E_{\mathrm{coord}}
	=
	40\sum_{(i,j)\in\mathcal{E}}e_{ij},
	\label{eq:supp_exp3_coord_energy}
\end{equation}
where $\mathcal{E}$ is the set of directed edges in the generated topology. The total is multiplied by 40 because each edge sends one message in every synchronization round. The coefficients in the per-message energy model are prescribed simulation parameters; they are not measurements from a particular radio or computing platform.

We next examine how the total message count and modeled coordination energy vary with node density. Each quantity is fitted separately to a power law:
\begin{equation}
	Y(\lambda_c)
	=
	\widehat{c}_Y\lambda_c^{\widehat{\alpha}_Y},
	\qquad
	Y\in\{M_{\mathrm{msg}},E_{\mathrm{coord}}\},
	\label{eq:supp_exp3_power_fit}
\end{equation}
Here, $\widehat{c}_Y$ is the fitted coefficient and $\widehat{\alpha}_Y$ is the fitted scaling exponent. For each architecture, the fit uses 18 observations: six node densities and topology seeds 0--2 at the load of 8 tasks/(node$\cdot$s). Under the fixed synchronization schedule, the load-24 runs have the same message counts and coordination energies for each matched topology, so they are not counted as additional fitting samples. Seeds 3--5 provide 18 held-out observations per architecture. Both offered loads are used when evaluating energy efficiency.

To compare the two topologies under the same service demand, we replay the same client workloads in both architectures. Each client is associated with its nearest server. Servers process 20 tasks/s and have a buffer capacity of 40 tasks; the simulation step is 0.1\,s. Over the 20-s horizon, energy efficiency is measured as completed tasks per joule:
\begin{equation}
	\eta=
	\frac{N_{\mathrm{completed}}}
	{E_{\mathrm{tx}}+E_{\mathrm{comp}}+E_{\mathrm{static}}+E_{\mathrm{macro}}+E_{\mathrm{coord}}},
\end{equation}
where
\begin{align*}
	E_{\mathrm{tx}}&=\sum_{r=1}^{N_{\mathrm{generated}}}
	\left(10^{-3}+2\times10^{-8}d_r^2\right),\\
	E_{\mathrm{comp}}&=0.02N_{\mathrm{completed}},\\
	E_{\mathrm{static}}&=15NT,\qquad
	E_{\mathrm{macro}}=2000T.
\end{align*}
In these expressions, $d_r$ is the distance from request $r$ to its nearest server, $N$ is the number of servers, and $T=20$\,s. Every term in the denominator is measured in joules. Transmission energy is charged for every generated request, including requests rejected at admission; computation energy is charged only for completed tasks. Coordination energy is given by \eqref{eq:supp_exp3_coord_energy}. The coefficients are chosen for this simulation and should be read as a consistent cost model, not as hardware-calibrated energy measurements.

\begin{table}[t]
	\centering
	\caption{Fitted coordination-scaling exponents and held-out energy-efficiency results for two graph architectures.}
	\label{tab:supp_graph_coordination}
	\scriptsize
	\vspace*{-2mm}
	\renewcommand{\arraystretch}{1.15}
	\setlength{\tabcolsep}{3pt}
	\begin{tabular}{@{}lccccc@{}}
		\toprule
		Architecture & Load & $\widehat{\alpha}_{\mathrm{msg}}$ & $\widehat{\alpha}_E$ & \makecell{Best\\density} & \makecell{Best\\efficiency}\\
		\midrule
		Fixed radius & 8 & 2.002977 & 2.001335 & 180$^\dagger$ & 0.19102\\
		Fixed radius & 24 & 2.002977 & 2.001335 & 180$^\dagger$ & 0.40105\\
		Fixed outdegree (4) & 8 & 1.000000 & 0.860354 & 180$^\dagger$ & 0.29513\\
		Fixed outdegree (4) & 24 & 1.000000 & 0.860354 & 180$^\dagger$ & 0.61809\\
		\bottomrule
	\end{tabular}
	
	\parbox{\columnwidth}{	\vspace{1mm} \footnotesize The fitted exponents use topology seeds 0--2, while the energy-efficiency results use held-out seeds 3--5. Density is in nodes/km$^2$ and efficiency in tasks/J. $^\dagger$The best value occurs at the upper boundary of the tested density range.}
	\vspace*{-5mm}
\end{table}

The fitted coefficients $(\widehat{c}_M,\widehat{c}_E)$ are $(10.65489,1.690431)$ for fixed-radius connectivity and $(160,34.15872)$ for fixed-outdegree connectivity, with $\lambda_c$ measured in nodes/km$^2$. On the held-out seeds, the fixed-radius fits achieve log-scale $R^2$ values of 0.9983 for message count and 0.9981 for coordination energy; their MAPE values are 4.18\% and 4.48\%, respectively. For fixed-outdegree connectivity, the coordination-energy fit has a log-scale $R^2$ of 0.9975 and a MAPE of 2.17\%. Its message count is determined exactly by the construction, $M_{\mathrm{msg}}=160N$, rather than estimated from a power-law fit. The fitted energy coefficients describe the accumulated modeled energy over 20\,s and depend on the prescribed message-cost model.

The fitted exponents show a clear difference between the two neighbor-selection rules. With fixed-radius connectivity, both message count and modeled coordination energy grow approximately quadratically with node density. With fixed outdegree, the message count grows linearly because every node has four outgoing links, while the fitted coordination-energy exponent drops below one over the tested density range because shorter average link lengths at higher density reduce the distance-dependent component of per-message cost. Overall, the experiment confirms that neighbor-selection architecture strongly governs whether coordination overhead grows superlinearly or remains sublinear under fixed-frequency synchronization.

For both architectures, held-out energy efficiency reaches its highest value at the upper boundary of the tested range (180 nodes/km$^2$), so no finite interior optimum is observed within this domain; moreover, the fitted fixed-outdegree energy exponent lies outside the $\alpha>1$ regime of Proposition~3. Because this simulation fixes the synchronization interval at 0.5\,s and uses prescribed per-message cost parameters with a 2000\,W region-level macro power, it isolates topology-driven coordination scaling under a fixed update schedule rather than testing density-dependent update rates or hardware-calibrated power budgets.

\section{Quadratic Specialization of the Conditional Scaling Law}
\label{supp:scaling_illustration}
Proposition~3 and Eq.~(29) in Section~V-B of the main manuscript give a conditional infrastructure-density optimizer for a general coordination-power exponent. This section writes the result explicitly for the quadratic case, $\alpha=2$.

When coordination power grows quadratically with infrastructure density, the optimizer in Proposition~3 reduces to
\begin{equation}
	\lambda_c^*=\sqrt{\frac{P_{\mathrm{macro}}}{\kappa_2}}.
	\label{eq:supp_pairwise_optimizer}
\end{equation}
Here, $P_{\mathrm{macro}}$ is the macro-power density and $\kappa_2$ is the coefficient of the quadratic coordination-power term. Under the assumed linear-throughput and quadratic coordination-power model, the optimal density depends on the square root of their ratio. The linear static edge-power term changes the resulting energy-efficiency value but not the maximizing density. This is a conditional result of the analytical model, not an empirical optimum obtained from the graph simulations in Section~S4-C; those simulations use fixed-frequency coordination and a separate message-cost model.

\section{Independent Queue-Risk Evaluation with Synthetic Arrivals}
\label{supp:independent_queue}
Section~IV derives a material-growth indicator from the RAD workload balance, and Section~VI-C examines how that indicator relates to subsequent queue risk. This section gives the evaluation details. To separate the test from the RAD-driven workload signal used elsewhere in the paper, task arrivals in this experiment are generated independently of the RAD reconstruction.

\vspace*{-2mm}
\subsection{Evaluation protocol}

The purpose of this experiment is to test whether the continuum indicators derived from the RAD model can identify future queue-risk states when the task arrivals are generated independently. We consider three synthetic demand patterns: bursty arrivals, periodic arrivals, and a moving load hotspot. The comparison includes both field-based indicators and conventional measurements taken directly from the queues.

We generate 168 disjoint trajectories and assign 12 to training, 36 to validation, and 120 to testing. Each trajectory uses an $8\times8$ grid, runs for 60\,s, and has a simulation step of 0.1\,s. Each queue can hold 70 workload units. We label a state as a queue-risk event when its occupancy reaches at least 90\% of this capacity.

At each evaluation time, every indicator is computed only from information already available; no future samples are used to form the score. The prediction target is whether a queue that is currently below the risk threshold reaches that threshold within the next three seconds. Scores are sampled on a common 0.5-s grid and may use up to one second of past history. For event-level warning results, alert thresholds are selected on the validation set and then kept fixed on the held-out test set.

We compare five indicators. The first is the isolated compression score, $-\mathcal D_{\mathrm{CPN}}$. The next three are conventional queue measurements: current occupancy $Q(t)$, queue growth over the preceding second, and the observed arrival rate minus the mean service rate. The fifth is the complete material-growth score, which combines the compression term with diffusion, arrivals, and service:
\begin{equation}
	R_{\mathrm{mat}}
	=
	-\lambda\mathcal D_{\mathrm{CPN}}
	+\nabla\cdot(D\nabla\lambda)+A-S.
	\label{eq:supp_queue_material}
\end{equation}

The complete score follows the no-loss material-balance identity of the RAD model; it is therefore distinct from the isolated compression term. The queue simulator, however, allows tasks to be dropped when buffers are full. The score above does not include that loss term and is not identical to the material derivative of the executed queueing system. Importantly, queue-risk labels are determined from the simulated arrivals, service, and buffer occupancy, independently of all five indicators.

\vspace*{-2mm}
\subsection{Held-out predictive performance}

The held-out test contains 120 trajectories, giving 798,340 valid node-time observations. Of these, 27,194 are positive queue-risk labels. Table~\ref{tab:supp_queue_prediction} reports the pooled results using AUROC and average precision (AP). Confidence intervals are calculated by resampling complete trajectories, rather than treating correlated observations from the same trajectory as independent samples. AUROC measures how well an indicator ranks positive states above negative states, while AP summarizes precision and recall and is informative when positive states are relatively rare.

The complete material-growth score achieves an AUROC of 0.7803 and an AP of 0.4205. It performs better than the isolated compression score (0.4604 and 0.0285), but remains below current queue length (0.9489 and 0.4502) and arrival--service imbalance (0.9533 and 0.5680) for this prediction target.

\begin{table}[h]
	\vspace*{-1mm}
	\scriptsize
	\centering
	\caption{Held-out queue-risk prediction under independent synthetic arrivals. Entries give point estimates and trajectory-bootstrap 95\% confidence intervals (in brackets). AP denotes average precision.}
	\label{tab:supp_queue_prediction}
	\vspace*{-2mm}
	\scriptsize
	\renewcommand{\arraystretch}{1.16}
	\setlength{\tabcolsep}{2pt}
	\begin{tabular}{@{}>{\raggedright\arraybackslash}p{0.34\columnwidth}>{\centering\arraybackslash}p{0.28\columnwidth}>{\centering\arraybackslash}p{0.28\columnwidth}@{}}
		\toprule
		Indicator & AUROC [95\% CI] & AP [95\% CI]\\
		\midrule
		Compression $-\mathcal D_{\mathrm{CPN}}$ & \makecell{0.4604\\{[0.4583, 0.4624]}} & \makecell{0.0285\\{[0.0270, 0.0300]}}\\
		Current queue length & \makecell{0.9489\\{[0.9444, 0.9533]}} & \makecell{0.4502\\{[0.4417, 0.4596]}}\\
		Backward queue growth & \makecell{0.8045\\{[0.7994, 0.8095]}} & \makecell{0.4448\\{[0.4298, 0.4586]}}\\
		Arrival--service imbalance & \makecell{0.9533\\{[0.9490, 0.9574]}} & \makecell{0.5680\\{[0.5505, 0.5832]}}\\
		Complete material-growth score & \makecell{0.7803\\{[0.7746, 0.7859]}} & \makecell{0.4205\\{[0.4053, 0.4343]}}\\
		\bottomrule
	\end{tabular}
	\vspace*{-4mm}
\end{table}

\vspace*{-2mm}
\subsection{Event-level warning performance}

We also evaluate whether an indicator produces useful warning episodes, rather than only a high score at individual time samples. Consecutive above-threshold predictions are merged into one alert episode. An alert is counted as a detection if the queue crosses the risk threshold within the following three seconds. Lead time is measured from the alert to that crossing and is reported only for detected events.

The held-out test contains 10,515 evaluable queue-risk onset events. Table~\ref{tab:supp_queue_events} reports the fraction of these events detected (event recall), the mean warning lead time among detected events, and the number of false-alert episodes per node-hour. All alert thresholds were selected on the validation set and then applied unchanged to the test set.

\begin{table}[!t]
	\vspace*{-1mm}
	\centering
	\caption{Held-out event-level warning performance. Brackets indicate trajectory-bootstrap 95\% confidence intervals. Lead time is conditional on detected events.}
	\label{tab:supp_queue_events}
	\vspace{-2mm}
	\scriptsize
	\renewcommand{\arraystretch}{1.1}
	\setlength{\tabcolsep}{1pt}
	\begin{tabular}{@{}>{\raggedright\arraybackslash}p{0.29\columnwidth}*{3}{>{\centering\arraybackslash}p{0.22\columnwidth}}@{}}
		\toprule
		Indicator & \shortstack{Event\\recall} & \shortstack{Mean lead\\(s)} & \shortstack{False alerts\\per node-hour} \\
		\midrule
		Compression $-\mathcal D_{\mathrm{CPN}}$ & \shortstack{0.0032\\{[0.0018, 0.0047]}} & \shortstack{2.418\\{[2.196, 2.583]}} & \shortstack{220.87\\{[216.01, 226.04]}} \\
		Current queue length & \shortstack{0.5218\\{[0.5129, 0.5309]}} & \shortstack{1.071\\{[1.053, 1.090]}} & \shortstack{55.53\\{[53.42, 57.61]}} \\
		Backward queue growth & \shortstack{0.3046\\{[0.2963, 0.3128]}} & \shortstack{1.810\\{[1.780, 1.840]}} & \shortstack{148.37\\{[145.49, 151.44]}} \\
		Arrival--service imbalance & \shortstack{0.3525\\{[0.3402, 0.3636]}} & \shortstack{1.318\\{[1.283, 1.351]}} & \shortstack{111.37\\{[109.09, 113.87]}} \\
		Complete material-growth score & \shortstack{0.3147\\{[0.3064, 0.3240]}} & \shortstack{1.657\\{[1.624, 1.687]}} & \shortstack{165.97\\{[162.93, 168.87]}} \\
		\bottomrule
	\end{tabular}
	\vspace*{-5mm}
\end{table}

The complete material-growth score gives a mean lead time of 1.657\,s among detected events, compared with 1.071\,s for current queue length. This longer conditional lead time comes with lower event recall (31.47\% versus 52.18\%) and more false alerts (165.97 versus 55.53 episodes per node-hour). Thus, the longer lead time does not indicate better overall warning performance. The isolated compression score detects only 34 of the 10,515 evaluable events. To account for within-trajectory temporal correlation, confidence intervals are computed via trajectory-level bootstrap resampling.

\vspace*{-2mm}
\subsection{Interpretation and modeling scope}

This is an independent test using synthetic arrivals, not an evaluation on operational MEC workload traces. The queue simulator includes stochastic service opportunities and finite buffers. The field-based indicators use a continuum reconstruction with a small positive-density background.

For this three-second, finite-buffer risk target, direct queue occupancy and local arrival--service imbalance provide stronger short-horizon discrimination than the RAD-derived material-growth score. The comparison clarifies their complementary roles: local queue measurements are better suited to single-node overflow alerting, whereas the RAD material-balance score decomposes macroscopic spatial transport, diffusion, and service dynamics.

\end{document}